\documentclass[pdflatex,sn-nature]{sn-jnl}

\usepackage{physics2}
\usepackage{siunitx}
\DeclareSIUnit{\gauss}{G}
\usepackage{graphicx}%
\usepackage{multirow}%
\usepackage{amsmath,amssymb,amsfonts}%
\usepackage{amsthm}%
\usepackage{mathrsfs}%
\usepackage[title]{appendix}%
\usepackage{xcolor}%
\usepackage{textcomp}%
\usepackage{manyfoot}%
\usepackage{booktabs}%
\usepackage{algorithm}%
\usepackage{algorithmicx}%
\usepackage{algpseudocode}%
\usepackage{listings}%
\usepackage{gensymb}
\usepackage{lineno}

\AtBeginDocument{\let\citeM\cite}

\begin{document}
\title[Article Title]{A continuous atomic-beam optical lattice clock with no dead time}

\author[1,2]{\fnm{Yang}\sur{Zhang}}
\equalcont{These authors contributed equally to this work.}
\author[1,2]{\fnm{Qucheng}\sur{Miao}}
\equalcont{These authors contributed equally to this work.}
\author[1,2]{\fnm{Chonghang}\sur{Chen}}
\equalcont{These authors contributed equally to this work.}
\author[1,2,3]{\fnm{Yu-Chen}\sur{Zhang}}
\author[1,2,3]{\fnm{Xiang}\sur{Zhang}}
\author[2,3]{\fnm{Lei}\sur{Hou}}
\author[2,4]{\fnm{Fa-Xi}\sur{Chen}}
\author[1,2,3]{\fnm{Wen-Xuan}\sur{Song}}
\author[2,3]{\fnm{Jian-Yu}\sur{Guan}}
\author[1,2]{\fnm{Pei-Ru}\sur{Dong}}
\author[1,2,3]{\fnm{De-Quan}\sur{Kong}}
\author[1,2,3]{\fnm{Jia-Hao}\sur{Zhang}}
\author[1,2,3]{\fnm{Long-Fei}\sur{Liao}}
\author[1,2,3]{\fnm{Yu-Lin}\sur{Zhu}}
\author[2,3]{\fnm{Xing-Yang}\sur{Cui}}
\author[1,2,3]{\fnm{Ping}\sur{Xu}}
\author[2,3]{\fnm{Peng}\sur{Liu}}
\author[1,3]{\fnm{Jie}\sur{Li}}
\author[1,2,3]{\fnm{Xiao}\sur{Jiang}}
\author[2,4]{\fnm{Hua-Qing}\sur{Zhang}}
\author[2,3]{\fnm{Shao-Mao}\sur{Wang}}
\author[4]{\fnm{Li-Bo}\sur{Li}}
\author[1,2,3]{\fnm{Qi}\sur{Shen}}
\author[1,2,3]{\fnm{Sheng-Kai}\sur{Liao}}
\author[1,2,3]{\fnm{Juan}\sur{Yin}}
\author[1,2,3]{\fnm{Cheng-Zhi}\sur{Peng}}
\author[1,2,3,4]{\fnm{Qiang}\sur{Zhang}}
\author[1,2,3]{\fnm{Hai-Feng}\sur{Jiang}}
\author[1,2,3]{\fnm{Han-Ning}\sur{Dai}}
\author[1,2]{\fnm{Xiang-Pei}\sur{Liu}}
\author[1,2,3,5]{\fnm{Yu-Ao}\sur{Chen}}
\author[1,2,3]{\fnm{Jian-Wei}\sur{Pan}}

\affil[1]{Hefei National Research Center for Physical Sciences at the Microscale and School of Physical Sciences, University of Science and Technology of China, Hefei, China}
\affil[2]{Hefei National Laboratory, University of Science and Technology of China, Hefei, China}
\affil[3]{Shanghai Research Center for Quantum Sciences and CAS Center for Excellence in Quantum Information and Quantum Physics, University of Science and Technology of China, Shanghai, China}
\affil[4]{Jinan Institute of Quantum Technology and CAS Center for Excellence in Quantum Information and Quantum Physics, University of Science and Technology of China, Jinan, China}
\affil[5]{New Cornerstone Science Laboratory, School of Emergent Technology, University of Science and Technology of China, Hefei, China}

\abstract{\unboldmath
Optical lattice clocks offer unprecedented precision\cite{Ludlow2015RoMP,McGrew2018N,Oelker2019NP,Aeppli2024PRL, Marshall2025PRL,Lindvall2025PRA, Zhang2026PRL,Jia2026M,Arnold2026N}, yet conventional cyclic architectures suffer from Dick noise\cite{Santarelli1998IToUFaFC} and strict reliance on ultrastable optical cavities. Here we report an $^{88}\mathrm{Sr}$ continuous atomic-beam lattice (CABLE) clock with no dead time. By steadily extracting atoms from a 3D magneto-optical trap reservoir\cite{Bennetts2017PRL} into a moving optical lattice and implementing spatial Ramsey spectroscopy\cite{Katori2021APE}, the system eliminates interrogation dead time and achieves intrinsic immunity to Dick noise.
Controlled frequency-noise injection further demonstrates robust closed-loop tracking under large laser perturbations with low residual servo noise.
Frequency noise analysis indicates the potential to achieve a fractional frequency instability at the $10^{-19}$ level beyond \qty{1000}{\second}. A remote frequency comparison with an independent strontium optical lattice clock\cite{Li2024M,Jia2026M} across a \qty{750}{\kilo\meter} optical fiber link\cite{Chen2026LS&A} establishes an upper bound on the fractional frequency instability below $2\times 10^{-18}$ at averaging times exceeding \qty{20000}{\second}. The CABLE architecture provides a practical platform for pursuing extreme frequency stability and developing transportable and spaceborne optical clocks.}

\maketitle

\section*{Introduction}
Optical clocks have achieved stability and accuracy at the $10^{-19}$ level following decades of significant progress\cite{Ludlow2015RoMP,McGrew2018N,Oelker2019NP,Aeppli2024PRL, Marshall2025PRL,Lindvall2025PRA, Zhang2026PRL,Jia2026M,Arnold2026N}. By virtue of this superior performance, optical clocks are poised to redefine the SI second\cite{Dimarcq2024M} previously based on their microwave 
counterparts and serve as the cornerstone of the future timekeeping infrastructure\cite{Milner2019PRL}. Beyond metrology, their fine frequency resolution positions them as a powerful probe and promises new breakthroughs in various applications, such as relativistic geodesy\cite{Grotti2018NP, Mehlstaeubler2018RoPiP, McGrew2018N}, dark matter searches\cite{Safronova2018RoMP,Filzinger2023PRL} and gravitational wave detection\cite{Vutha2015NJoP,Kolkowitz2016PRD}.

Closed-loop operation of an optical clock relies on interrogating an ultranarrow atomic transition to stabilize the frequency of an optical local oscillator (OLO). 
In the absence of environmental perturbations, 
the achievable stability is fundamentally limited by quantum projection noise (QPN) and Dick noise\cite{Santarelli1998IToUFaFC}, which arises from the aliasing of high-frequency OLO noise during the cyclic dead time required for atomic state preparation and detection.
Neutral-atom optical lattice clocks leverage large atomic ensembles to suppress QPN, leaving Dick noise as the primary bottleneck for practical stability even with OLOs stabilized to cryogenic silicon cavities\cite{Matei2017PRL,Oelker2019NP}.
To eliminate Dick noise, zero-dead-time (ZDT) operation of clocks via interleaved interrogation of two independent atomic ensembles has been proposed\cite{Biedermann2013PRL}, allowing the instability to average down as $1/\tau$ until the fundamental QPN limit is reached. This approach has been demonstrated in both microwave\cite{Biedermann2013PRL} and optical clocks\cite{Schioppo2016NP,Liu2025PRL}, reaching the $10^{-19}$ fractional frequency instability level in the optical domain\cite{Liu2025PRL}.

Although effective, dual-ensemble ZDT architectures require duplicated physical hardware and added system complexity. Moreover, nonuniform interrogation sensitivity functions still permit residual Dick noise leakage\cite{Westergaard2010IToUFaFC,Schioppo2016NP}, particularly under Rabi excitation.
Atomic-beam architectures offer an alternative approach, in which spatially separated state preparation and clock interrogation operate continuously, yielding a time-invariant sensitivity profile that intrinsically eliminates Dick noise aliasing.
Thermal-beam microwave clocks originally realized the SI second\cite{ESSEN1955N}, and optical Ramsey--Bord\'{e} clocks using thermal or cold beams have likewise been demonstrated\cite{Olson2019PRL,Tobias2025PRL,Offer2026O}, though kHz-scale linewidths restrict their fractional frequency instability to the $10^{-16}$ level. Recently, architectures combining optical lattice confinement with continuous beam operation have been proposed\cite{Katori2021APE,Mishin2021APE}. In these schemes, an ultracold atomic beam conveyed by a moving optical lattice undergoes spatial Ramsey or Rabi interrogation mediated by localized magnetic fields, replacing conventional pulsed time-domain interrogation. Under feasible experimental parameters, the instability is predicted to scale as $1/\tau$ into the $10^{-18}$ regime and beyond. Although ultracold atomic beams\cite{Takeuchi2023APE,Okaba2024PRA,Cline2025PRL} and Hz-scale clock spectra have been demonstrated\cite{Nishida2026NC}, closed-loop operation of a continuous atomic-beam optical lattice clock has yet to be achieved.

Here we report the closed-loop operation and frequency instability characterization of an $^{88}\mathrm{Sr}$ continuous atomic-beam lattice (CABLE-Sr) clock. A steady-state 3D magneto-optical trap (MOT) operating on the $^{1}\mathrm{S}_{0} \rightarrow {}^{3}\mathrm{P}_{1}$ intercombination transition serves as the reservoir\cite{Bennetts2017PRL}, from which a moving optical lattice extracts a continuous atomic beam with a maximum flux of $2.5\times 10^{8}\,\mathrm{atoms\,s^{-1}}$ at a velocity of \qty{10}{\centi\meter\per\second}. We implement spatial Ramsey spectroscopy to achieve ZDT clock feedback\cite{Katori2021APE}, observing Ramsey fringes with a linewidth of \qty{1.63}{\hertz} and a contrast of 0.66. Using frequency modulation (FM) spectroscopy, we continuously stabilize the OLO to the central clock resonance. 
Controlled frequency-noise injection onto the OLO demonstrates robust closed-loop tracking under large laser perturbations and confirms low residual in-loop servo noise.
By quantifying the frequency shift coefficients and external noise amplitudes, we project that a fractional frequency instability at the $10^{-19}$ level is achievable beyond averaging times of \qty{1000}{\second}. Furthermore, a remote comparison with an independent $^{87}\mathrm{Sr}$ optical lattice clock across a \qty{750}{\kilo\meter} optical frequency dissemination (OFD) link\cite{Chen2026LS&A} yields an instability below $2\times 10^{-18}$ at averaging times beyond \qty{20000}{\second}, establishing an upper bound on the intrinsic performance of the CABLE-Sr system. Our work demonstrates a ZDT optical lattice clock operating with a continuous atomic beam, providing a practical pathway for pushing the limits of frequency stability.

\section*{Continuous ultracold atomic beam}

\begin{figure*}[htbp]
    \centering
    \includegraphics[width=1\textwidth]{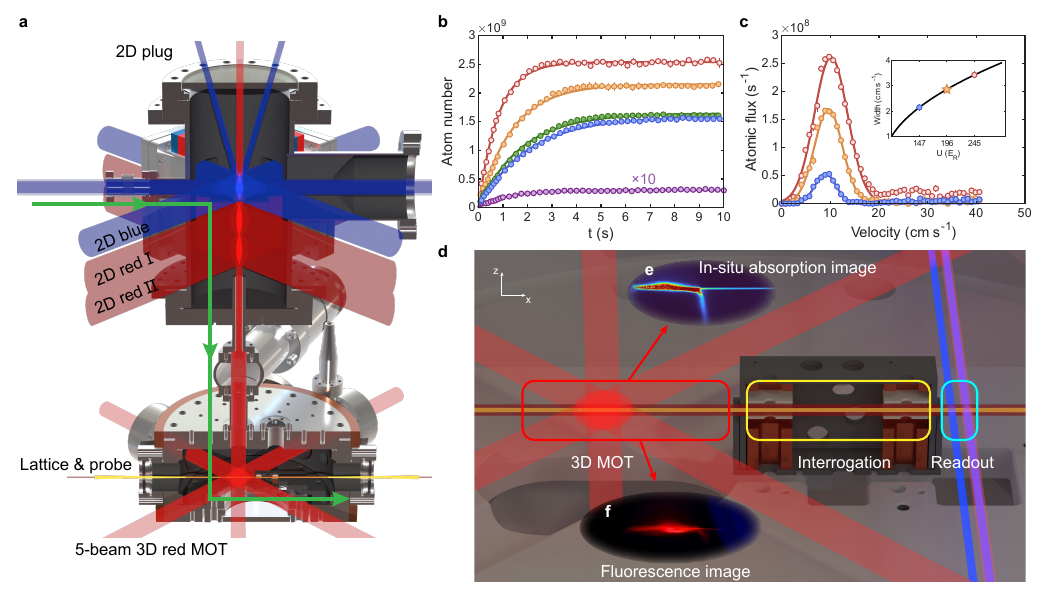}
    \caption{Experimental apparatus and generation of the continuous atomic beam. \textbf{a}, Overview of the vacuum system. The green arrow traces the atomic-beam trajectory. Following transverse cooling and Zeeman slowing, atoms are captured and deflected $90^\circ$ downward by a 2D blue MOT. Two 2D red cooling stages minimize transverse beam divergence prior to loading into a steady-state five-beam 3D red MOT. A moving optical lattice continuously extracts and transports the atomic beam toward the clock interrogation region. \textbf{b}, Loading dynamics of the 3D MOT under various configurations. The bottom purple curve represents the loading reference with only the 2D blue MOT enabled (scaled by a factor of 10 for clarity). The blue, green, orange, and red curves depict the loading performance as the 2D red I, 2D red II, 2D plug, and \qty{448}{\nano\meter} repumping in the Zeeman slower (details will be presented in a forthcoming publication) are sequentially activated. \textbf{c}, Atomic beam flux versus transport velocity for different lattice trap depths at the MOT center. Data points show the measured atomic flux at the readout zone for an optical power per lattice beam of \qty{3}{\watt} (blue), \qty{4}{\watt} (orange; closed-loop operating point), and \qty{5}{\watt} (red). Solid curves are Gaussian fits. The inset shows the extracted Gaussian widths versus trap depth, where the solid line represents a fit proportional to $\sqrt{U-U_c}$. \textbf{d}, Zoomed-in view of the 3D MOT chamber, divided into three functional zones: 3D MOT, interrogation, and readout. \textbf{e}, \textbf{f}, In-situ absorption imaging (e) and fluorescence imaging (f) of the 3D MOT and continuous atomic beam. The error bars denote the standard error of the mean (s.e.m.) and are not visible when smaller than the data markers.} 
    \label{fig1}
\end{figure*}

The experimental setup is illustrated in Fig.~\ref{fig1}\textbf{a}. We generate a steady-state 3D red MOT operating on the narrow $^{1}\mathrm{S}_{0} \rightarrow {}^{3}\mathrm{P}_{1}$ transition (Methods) as a low-temperature atomic reservoir following a previously demonstrated scheme\cite{Bennetts2017PRL}. A three-stage 2D cooling scheme in the 2D MOT chamber captures and guides the atomic beam into the 3D MOT chamber, where it is further cooled and trapped by a five-beam 3D red MOT\cite{Ilzhoefer2018PRA}. The inner surfaces of both vacuum chambers are coated with a nanocarbon film to suppress stray light, thereby minimizing light-induced heating and enhancing the signal-to-noise ratio (SNR) during clock readout. Figure~\ref{fig1}\textbf{b} presents the 3D MOT loading dynamics under different configurations. With all auxiliary enhancement measures enabled, the saturated atom number and loading rate increase by factors of 84 and 126, respectively, compared with the reference configuration using only the 2D blue MOT. Ultimately, we achieve a steady-state 3D MOT with a typical loading rate of $3\times 10^{9}~\mathrm{atoms\,s^{-1}}$, a saturated atom number of $2.5\times 10^{9}$, a vertical temperature below \qty{10}{\micro\kelvin}, and a lifetime of \qty{1.8}{\second}.

To continuously extract atoms from the 3D MOT toward the clock interrogation and readout zones (Fig.~\ref{fig1}\textbf{d}), a moving optical lattice formed by two counter-propagating beams at the magic wavelength is superimposed onto the MOT reservoir in the horizontal plane. To maintain a deep and uniform trap along the transport path, the lattice beams are focused to axially displaced elliptical waists\cite{Matthies2024PRA} (Methods and Extended Data Fig.~\ref{Lattice}). 
In the adiabatic regime, the atomic transport velocity is precisely controlled by the relative frequency detuning between the lattice beams (Extended Data Fig.~\ref{Flux}). To suppress velocity broadening induced by fiber-link fluctuations and mechanical vibrations, the two beams are tightly phase-locked through an interference path designed to maximize common-mode noise rejection.

To optimize the lattice loading efficiency, the atomic cloud is elongated along the lattice axis by tuning the bias magnetic fields and the alignment of the 3D MOT beams (Fig.~\ref{fig1}\textbf{e}, \textbf{f}), maximizing the spatial overlap with the optical lattice. Furthermore, the imbalanced scattering force generates a directed atomic flow that naturally facilitates subsequent loading into the moving optical lattice. A cloud of $2.6\times 10^{7}$ atoms can be loaded from the saturated MOT reservoir into the standing-wave optical lattice with an exponential time constant of \qty{16}{\milli\second}, setting an upper bound of $1.6\times 10^9\,\mathrm{atoms\,s^{-1}}$ on the achievable atomic flux. The measured lattice trapping lifetime exceeds \qty{12}{\second} inside the magnetic shield with all laser beams for closed-loop operation enabled.

We quantify the steady-state atomic flux as a function of transport velocity and lattice trap depth $U$ (Fig.~\ref{fig1}\textbf{c} and Methods). Phenomenological Gaussian fits are used to capture the velocity dependence. 
The fitted widths scale approximately as $\sqrt{U-U_c}$\cite{Okaba2024PRA} (Fig.~\ref{fig1}\textbf{c}, inset).
In the low-velocity regime, the flux is primarily suppressed by prolonged exposure to the MOT cooling beams, which induce significant heating and atom loss. In the high-velocity regime, the flux decreases as the kinetic energy becomes comparable to the finite lattice trap depth.  A peak flux of $2.5\times 10^{8}\,\mathrm{atoms\,s^{-1}}$ is achieved at a nearly depth-independent velocity of approximately \qty{10}{\centi\meter\per\second}, reflecting the balance between light-assisted losses and lattice capture efficiency. Using sideband spectroscopy (Methods), we measure an atomic temperature of approximately \qty{5}{\micro\K} during nominal closed-loop operations. 
This high-flux, low-temperature continuous atomic beam provides a strong foundation for next-generation ZDT clocks and serves as a versatile resource for quantum technologies.

\section*{Spatial Ramsey spectroscopy}

\begin{figure*}[htbp]
    \centering
    \includegraphics[width=1\textwidth]{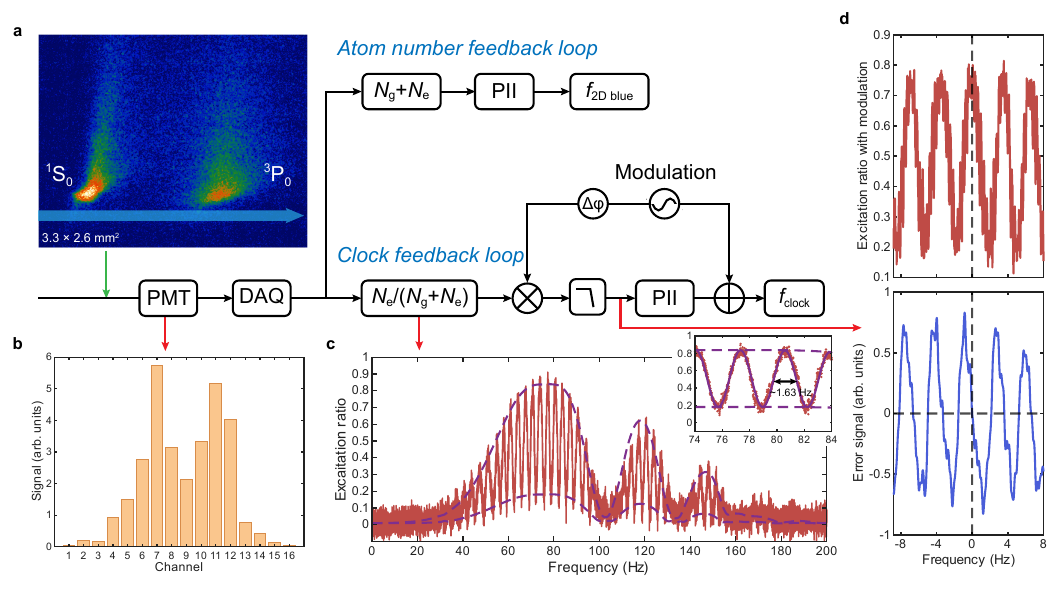}
    \caption{Schematic diagram of closed-loop operation and clock spectroscopy. A flow diagram illustrates the dual-loop control architecture comprising the atom number stabilization loop and the clock feedback loop. \textbf{a}, Fluorescence image of clock excitation, with the arrow marking the atomic transport direction. \textbf{b}, Spatial readout profile captured by the 16-channel PMT array. \textbf{c}, Unmodulated Ramsey spectrum, where dashed lines indicate the fitted spectral envelope. Inset: zoomed-in view of the central Ramsey fringe, with the solid purple curve showing the numerical-model fit. The spectrum is acquired in a single 80-s scan. \textbf{d}, Frequency-modulated clock spectrum (upper) and the corresponding error signal (lower) at a modulation frequency of \qty{8.15}{\hertz}.}
    \label{fig2}
\end{figure*}

We perform continuous spatial Ramsey spectroscopy for ZDT clock feedback\cite{Katori2021APE}. Two localized magnetic field regions map conventional temporal Ramsey pulses onto the spatial domain via a magnetically induced clock transition\cite{Taichenachev2006PRL}. To realize this configuration, we construct a compact in-vacuum magnetic field module using a custom aluminum nitride printed circuit board (Methods). Two coil pairs with a center-to-center separation of \qty{18}{\milli\meter} define the free-evolution time for a given transport velocity and thereby determine the spectral linewidth. Although numerical simulations reveal an asymmetric Rabi envelope due to deviations from an ideal square-wave field profile, the central Ramsey fringes exhibit sufficiently high contrast for robust closed-loop frequency locking (Supplementary Information). The entire assembly is enclosed within a magnetic shield to isolate the clock interrogation zone from stray MOT fields and ambient magnetic fluctuations. An integrated resistance temperature detector monitors the module temperature in real time, enabling both characterization of the blackbody radiation (BBR) shift instability and thermal safety management.

After the atoms exit the interrogation zone, we determine the normalized excitation fraction by simultaneously measuring the ground- and excited-state populations via dual-spot fluorescence imaging in the readout region (Methods). This measurement also enables real-time monitoring and active stabilization of the atomic flux. An integrated in-vacuum objective lens enhances the fluorescence collection efficiency. To validate the readout protocol, we use a camera to capture the spatial fluorescence profile. Figure~\ref{fig2}\textbf{a} shows a representative image at a finite excitation fraction. In contrast, no discernible excited-state signal is observed without the two repumping lasers.

To overcome the low gain and long exposure times of the camera, which restrict the feedback bandwidth to approximately \qty{1}{\hertz} at an acceptable level of density broadening, we instead deploy a high-gain 16-channel photomultiplier tube (PMT) array with a \qty{1}{\milli\meter} channel pitch. Figure~\ref{fig2} outlines the overall readout and feedback architecture. A data acquisition (DAQ) unit collects the multi-channel fluorescence signals (Fig.~\ref{fig2}\textbf{b}) to determine both the clock excitation fraction and the total atomic flux. Two proportional-integral-double-integral (PII) loops simultaneously stabilize the clock frequency and the atomic flux, suppressing long-term drifts in the collisional density shift and related systematic effects. Figure~\ref{fig2}\textbf{c} shows a recorded Ramsey spectrum with a linewidth of \qty{1.63}{\hertz} and a contrast of 0.66 at a transport velocity of \qty{6.1}{\centi\meter\per\second}. To mitigate collisional broadening, we reduce the atomic flux to $2\times10^5\,\mathrm{atoms\,s^{-1}}$, corresponding to an average of 1.3 atoms per lattice site. Additional experimental parameters are provided in Extended Data Fig.~\ref{Self-comparison}.
Unless otherwise specified, all closed-loop operations in this work are performed under those operating conditions.

\section*{Closed-loop operation}
Unlike in conventional pulsed optical lattice clocks, which rely on interleaved probing on opposite slopes of the atomic fringe\cite{Ludlow2015RoMP}, the continuous operation of our CABLE architecture precludes sequential time-domain switching. However, locking directly to a single slope makes the error signal highly susceptible to lineshape fluctuations and introduces excess frequency noise. Instead, we employ FM spectroscopy to lock the clock laser to the resonance peak. The modulation frequency (\qty{8.15}{\hertz}) and amplitude are optimized to suppress intermodulation noise\cite{Joyet2001TIM} while balancing the discriminator slope and feedback bandwidth (Supplementary Information). Figure~\ref{fig2}\textbf{d} shows a representative FM spectrum alongside the generated error signal, whose zero crossing corresponds to the atomic resonance peak.

The feedback bandwidth governs the robustness of the clock system and its tolerance to clock-laser frequency noise. Determined by both the cutoff frequency of the digital demodulation filter and the response delay associated with the finite interrogation time, this bandwidth is constrained to the hertz level (Supplementary Information). Nevertheless, compared with conventional pulsed optical lattice clocks, our CABLE architecture achieves substantially lower feedback latency for a given clock linewidth, thereby relaxing the stability requirements on the clock laser.

\begin{figure}[htbp]
    \centering
    \includegraphics[width=0.5\textwidth]{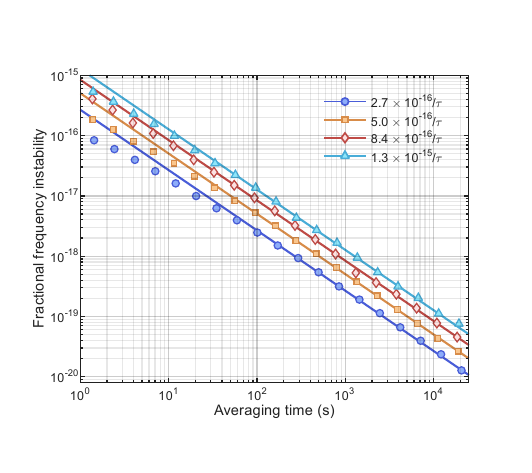}
    \caption{In-loop fractional frequency instability. Data points denote the overlapping Allan deviation (OADEV) of the in-loop fractional frequency instability under various injected flicker noise floors: zero baseline (blue), $4\times 10^{-16}$ (orange), $8\times 10^{-16}$ (red), $1.2\times 10^{-15}$ (cyan), with values specified as OADEV at \qty{1}{\second}. Solid lines represent $1/\tau$ fits. To prevent fringe hopping at higher injected noise levels, the clock spectral linewidth is increased from the nominal \qty{1.63}{\hertz} to \qty{3.26}{\hertz} for the red and cyan curves. The error bars indicate asymmetric 68.3\% confidence intervals calculated using the equivalent degrees of freedom (EDF) obtained from the Greenhall–Riley method, and are not visible when smaller than the data markers.}
    \label{fig3}
\end{figure}

This high-speed locking architecture enables robust closed-loop operation. To characterize the locking resilience against laser frequency noise, we evaluate the in-loop servo noise under deliberately injected flicker frequency noise (Fig.~\ref{fig3}). Across all tested levels, the in-loop servo instability follows a $1/\tau$ scaling, reaching $1.3\times 10^{-15}/\tau$ as the injected noise amplitude increases to $1.2\times 10^{-15}$. 
With the Dick effect inherently suppressed, in-loop servo noise constitutes the primary contribution from the OLO to the clock instability. These results demonstrate that the CABLE architecture substantially relaxes the stringent OLO requirements for achieving fractional frequency instability at or below $10^{-19}$, making it well suited for transportable and spaceborne optical clocks.

\section*{Frequency instability budget}

\begin{figure}[htbp]
    \centering
    \includegraphics[width=0.5\textwidth]{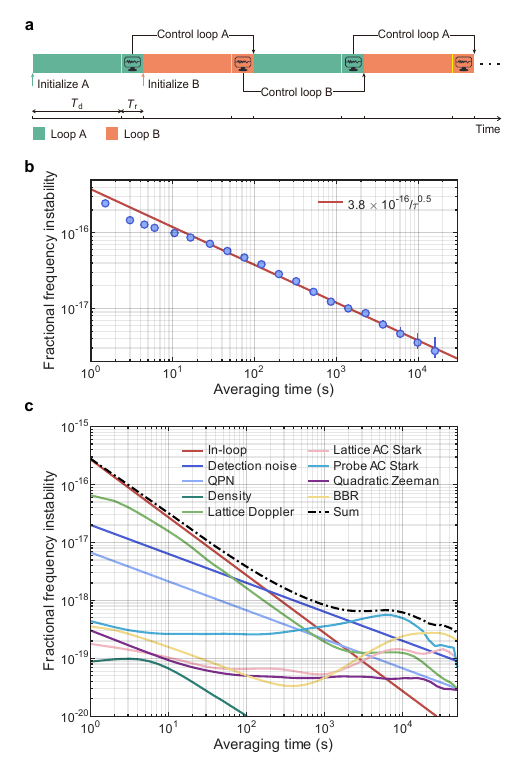}
    \caption{Frequency noise characterization. \textbf{a}, Time sequence of interleaved self-comparison for calibrating the systematic frequency shift coefficients. $T_{\mathrm{d}}=600\,\mathrm{ms}$ ($800\,\mathrm{ms}$ for the measurements of lattice light shift to achieve equilibration of the laser intensity) and $T_{\mathrm{r}}=150\,\mathrm{ms}$. \textbf{b}, Fractional frequency instability of the self-comparison measurement, fitted by the red solid line showing a $1/\sqrt{\tau}$ dependence. The error bars indicate asymmetric 68.3\% confidence intervals based on the Greenhall–Riley EDF and are not visible when smaller than the data markers. \textbf{c}, Summary of the estimated frequency noise budget in CABLE-Sr. The black dash-dotted line represents the quadrature sum of all plotted noise contributions. For the lattice light shift, a conservative \qty{100}{\mega\hertz} offset from the true magic frequency is assumed in the noise evaluation. Noise contributions below $1\times10^{-20}$ are not shown for visual clarity. Other effects without time-resolved instability curves, including beam-pointing-induced Doppler, stray-light, background-gas collisional, and DC Stark shifts, are discussed in Methods.}
    \label{fig4}
\end{figure}

In addition to in-loop servo noise, the clock frequency is affected by various systematic shifts and technical noise sources, including the Zeeman, probe-light, lattice-light, stray-light, moving-lattice Doppler, density and BBR shifts, as well as QPN, detection noise, and other minor effects. To quantitatively evaluate the stability floor of our CABLE-Sr clock and guide the global optimization of operating parameters, we construct a comprehensive frequency instability budget by recording the temporal fluctuations of the underlying physical parameters and calibrating their sensitivity coefficients (Methods and Extended Data Fig.~\ref{Self-comparison}).

Specifically, the sensitivity coefficients for the Zeeman, probe-light, lattice-light, and Doppler shifts are calibrated through a series of interleaved self-comparisons. In this mode, the atomic beam operates continuously while two independent feedback loops operate alternately as the target parameter is modulated (Fig.~\ref{fig4}\textbf{a}). Typically, a \qty{600}{\milli\second} delay is introduced prior to each \qty{150}{\milli\second} readout window to accommodate both parameter settling and the atomic transit time between the interrogation and readout zones. Figure~\ref{fig4}\textbf{b} shows a representative fractional frequency instability of a self-comparison, which follows a $3.8\times 10^{-16}/\sqrt{\tau/\mathrm{s}}$ scaling in quantitative agreement with numerical simulations (Supplementary Information). For each shift, at least four independent self-comparisons are performed to extract the sensitivity coefficient (Extended Data Fig.~\ref{Self-comparison}).

These measurements are designed to determine the frequency sensitivity coefficients for instability synthesis rather than to establish a complete systematic uncertainty budget based on rigorous physical modeling. Although large absolute shifts from the moving-lattice Doppler, Zeeman, and probe AC Stark effects make high-accuracy extrapolation to the unperturbed resonance frequency challenging (Supplementary Information), these limitations can be mitigated in future designs by employing a counter-propagating interrogation geometry with a fermionic isotope\cite{Mishin2021APE}.

The resulting instability budget is summarized in Fig.~\ref{fig4}\textbf{c}. At short averaging times, the total instability is dominated by in-loop servo noise following a $1/\tau$ scaling. At long averaging times, residual fluctuations in the probe-light shift become the primary limitation. Nevertheless, the evaluated budget indicates that the current configuration has the potential to reach a fractional frequency instability at the $10^{-19}$ level beyond \qty{1000}{\second}.

\section*{Remote optical clock comparison}

 \begin{figure}[htbp]
    \centering
    \includegraphics[width=0.5\textwidth]{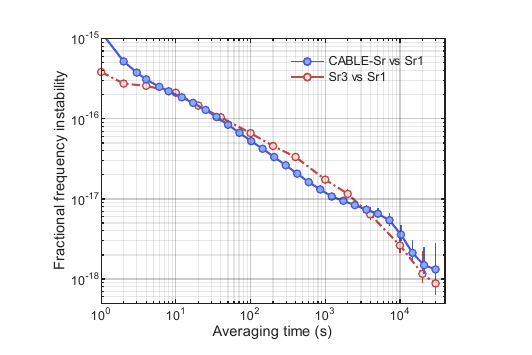}
    \caption{Fractional frequency instability of the remote clock comparison. The blue points show the OADEV of $\nu_{\text{beat}}/\nu_{1550}$ between CABLE-Sr and Sr1 after tidal-redshift correction, derived from a \qty{24}{\hour} beat-note record at a \qty{1}{\second} gate time. Twelve fringe-hopping events occurred, likely induced by occasional vibrational disturbances to the ultrastable cavity system, and were automatically corrected within \qty{30}{\second}. Prior to calculation, a total of 748 data points, comprising outliers from fiber-link glitches and \qty{1}{\minute} windows around these 12 events, were removed. The error bars indicate asymmetric 68.3\% confidence intervals based on the Greenhall–Riley EDF and are not visible when smaller than the data markers. A previous frequency comparison between Sr3 and Sr1 (red) is included for benchmarking (Fig.~4b of ref.~\citenum{Jia2026M}, which plots the comparison instability divided by $\sqrt{2}$; multiplied here by $\sqrt{2}$).
    }
    \label{fig5}
\end{figure}


To verify the out-of-loop instability, we perform a remote optical frequency comparison against an independent $^{87}\mathrm{Sr}$ optical lattice clock (Sr1) in Shanghai, whose experimental setup and frequency instability have been described previously\cite{Li2024M,Jia2026M}. The two clocks are linked across a \qty{430}{\kilo\meter} baseline by a \qty{750}{\kilo\meter} cascaded optical frequency dissemination (OFD) system, part of the fiber network reported in ref.~\citenum{Chen2026LS&A}. An optical frequency comb (OFC) in Shanghai transfers the frequency stability of Sr1 to a \qty{1550}{\nano\meter} dissemination laser, which is heterodyned in Hefei with a second OFC referenced to the CABLE-Sr clock. Owing to the negligible relative frequency difference between the two clocks, the fractional frequency instability derived from $\nu_{\mathrm{beat}}/\nu_{1550}$ corresponds to the quadrature sum of the individual clock instabilities.

At the $10^{-18}$ level of fractional instability, dynamic relativistic tidal redshift becomes a prominent effect in long-baseline optical clock comparisons\cite{Stahl2026Tidal,Hou2026Tidal} and should be carefully corrected. We evaluate the differential gravitational redshift driven by solid Earth tides and ocean tide loading using established geophysical models (Methods). 
After correcting for the tidal redshift, the remote beat signal reaches a fractional frequency instability below $2\times 10^{-18}$ at averaging times exceeding \qty{20000}{\second} (Fig.~\ref{fig5}). This measurement directly reflects the combined instability of the two clocks for timescales longer than \qty{100}{\second}, where frequency noise from the fiber link and the OFCs\cite{Oelker2019NP} is negligible. Beyond \qty{3000}{\second}, the measured instability overlaps within error bars with a previous comparison between Sr1 and another ZDT clock Sr3\cite{Liu2025PRL} reported in ref.~\citenum{Jia2026M}. These out-of-loop results place an upper bound on the intrinsic instability of CABLE-Sr.

\section*{Summary and outlook}
We have generated a high-flux continuous $^{88}\mathrm{Sr}$ atomic beam using a moving optical lattice and demonstrated robust closed-loop operation of the CABLE clock architecture, which is intrinsically immune to Dick noise. Our frequency noise analysis suggests that this architecture could reach a fractional frequency instability at the $10^{-19}$ level beyond \qty{1000}{\second}. A remote comparison against an independent $^{87}\mathrm{Sr}$ optical lattice clock over a \qty{750}{\kilo\meter} OFD link yields a fractional frequency instability below $2\times 10^{-18}$ at averaging times exceeding \qty{20000}{\second}.

This high stability makes the CABLE architecture a compelling candidate for next-generation optical timekeeping. By substantially relaxing the demands on ultrastable optical cavities, the continuous-beam scheme provides a practical platform for transportable and spaceborne optical clocks. Beyond timekeeping, the high-flux ultracold atomic beam demonstrated here offers a versatile source for realizing continuous superradiant active optical clocks\cite{Meiser2009PRL,Norcia2016SA,Dubey2025PRR,Cline2025PRL} and advancing neutral-atom quantum computing through continuous qubit replenishment\cite{Li2026S}.

\noindent\textbf{Note added.} During preparation of this manuscript, we became aware of an independent preprint reporting the closed-loop operation of a zero-dead-time optical lattice clock using continuously renewed $^{88}\mathrm{Sr}$ atoms\cite{Takeuchi2026arXiv}.



\section*{Methods}

\subsection*{Three-stage 2D cooling}

Strontium atoms effuse from an oven operated at \qty{430}{\degreeCelsius} during standard closed-loop operation (up to \qty{500}{\degreeCelsius} for peak flux characterization), and are transversely cooled and longitudinally Zeeman slowed on the blue $^{1}\text{S}_{0}\rightarrow{}^{1}\text{P}_{1}$ transition at \qty{461}{\nano\meter}. A \qty{448}{\nano\meter} repumping beam driving the $5s4d\,{}^{1}\text{D}_{2}\rightarrow5s8p\,{}^{1}\text{P}_{1}$ transition\citeM{Samland2024PRR,Okamoto2025PRA} is overlapped with the \qty{461}{\nano\meter} Zeeman slowing laser to enhance the cooling efficiency (details will be presented in a forthcoming publication).

The slowed atoms are captured and redirected vertically downward by a two-dimensional (2D) blue MOT. Each cooling beam has a power of approximately \qty{40}{\milli\watt}, a $1/e^{2}$ diameter of \qty{18}{\milli\meter} and a frequency detuning of \qty{-50}{\mega\hertz}. 
Four permanent magnets generate the quadrupole field, with a magnetic field gradient of approximately \qty{50}{\gauss\per\centi\meter} at the trap center (Extended Data Fig.~\ref{B_Profile}). 
Two \qty{461}{\nano\meter} plug beams are symmetrically crossed above the 2D blue MOT center, suppressing upward atomic escape while avoiding direct illumination of the downstream narrow-line red MOT.

Upon exiting the blue MOT, two successive cooling stages on the red $^{1}\text{S}_{0}\rightarrow{}^{3}\text{P}_{1}$ intercombination transition at \qty{689}{\nano\meter} are applied to further cool the atomic beam transversely, suppressing the divergence during propagation to the final 3D MOT and thereby enhancing the loading efficiency (Fig.~\ref{fig1}\textbf{b}).
The cooling beams in both stages are shaped into elliptical Gaussian profiles with $1/e^{2}$ diameters of $\qty{35}{\milli\meter} \times \qty{14}{\milli\meter}$, with the major axis aligned along the atomic trajectory to increase the interaction time.
To optically isolate the red cooling zone from stray scattered \qty{461}{\nano\meter} light, a thin metal baffle plate featuring a central aperture is installed between the blue and red stages.

The first red stage is operated as a broadband sawtooth-wave adiabatic-passage MOT\citeM{Bartolotta2018PRA,Snigirev2019PRA} leveraging the residual quadrupole field of the blue MOT. 
Each cooling beam delivers an optical power of \qty{20}{\milli\watt}, and is linearly frequency-swept over \qty{4}{\mega\hertz} with a modulation period of \qty{40}{\micro\s}.
Owing to the significantly diminished residual magnetic gradient (Extended Data Fig.~\ref{B_Profile}), the second red stage effectively functions as a narrow-band frequency-modulated optical molasses, employing an attenuated optical power of \qty{1.5}{\milli\watt} per beam and a reduced sweep range of \qty{400}{\kilo\hertz} with the same \qty{40}{\micro\second} period.

\subsection*{Steady-state 3D red MOT}
A five-beam 3D MOT operating on the red transition\cite{Ilzhoefer2018PRA} is implemented to capture the incoming atomic stream and serve as a steady-state ultracold reservoir for continuous atomic beam generation. By virtue of gravity, a single upward-propagating beam suffices to achieve stable trapping along the vertical axis. All the beams have a $1/e^{2}$ diameter of \qty{14}{\milli\meter}. A quadrupole magnetic field provides a vertical gradient of $0.5~\mathrm{G\,cm^{-1}}$ at the trap center. 
The downstream atomic beam is measured to have a mean velocity of \qty{4.7}{\meter\per\second} and a Gaussian width of \qty{0.6}{\meter\per\second} (Supplementary Information), exceeding the capture velocity range of the 3D red MOT.

To overcome this velocity mismatch, the vertical beam is frequency-modulated across two distinct frequency bands (Extended Data Fig.~\ref{RF_Spectrum}). 
The far-red-detuned band decelerates incoming atoms prior to their entry into the 3D MOT region via Zeeman slowing, utilizing the magnetic field in the reversed-gradient region of anti-Helmholtz coils.
This pre-deceleration successfully reduces the downward velocity to \qty{2.4}{\meter\per\second}, well within the capture range of the 3D MOT, as corroborated by numerical trajectory simulations (Supplementary Information).
The near-resonant band provides the final capture and cooling within the MOT region. 
These two cooling mechanisms require different light polarizations. We thus fine-tune the vertical beam's polarization slightly away from ideal $\sigma^{+}$ for the 3D MOT to optimize overall loading efficiency.

Inspired by the time-dependent frequency sweep and power attenuation used in conventional pulsed MOTs, we employ synchronized amplitude and frequency modulation to tailor the light spectrum of both the horizontal and vertical beams (Extended Data Fig.~\ref{RF_Spectrum}). By attenuating the power specifically for the near-resonant spectral component, we mitigate intensity-dependent heating and realize a low-temperature steady-state 3D MOT.

\subsection*{Moving optical lattice} 
The moving lattice is formed by two independent counter-propagating beams at the magic wavelength of \qty{813.4}{\nano\meter}.
The moving velocity $v_{\mathrm L}$ is governed by the relative frequency offset $\Delta\nu_{\mathrm L}$ according to $v_{\mathrm L}=\lambda_{\mathrm L}\Delta\nu_{\mathrm L}/2$, where $\lambda_{\mathrm{L}}$ is the wavelength of the lattice laser.
To suppress the velocity fluctuations induced by the phase noise accumulated along the optical fiber and free-space path, the two beams are heterodyned and tightly phase-locked to each other.

To maximize the lattice trap depth and trap volume during transportation under limited optical power, several technical optimizations are implemented. The beams are shaped into an elliptical profile using an anamorphic prism pair, yielding $1/e^2$ diameters of \qty{320}{\micro\meter} horizontally and \qty{160}{\micro\meter} along the gravity axis at the focal points. 
Furthermore, the focal positions are deliberately offset by \qty{50}{\milli\meter} to flatten the trapping potential over the transport path\cite{Matthies2024PRA}. 
Extended Data Fig.~\ref{Lattice} shows the beam waist profiles and the calculated trapping potential at a maximum optical power of 5 W per beam. Within the interrogation zone, the mean axial and radial lattice depths are $270\,E_{\mathrm R}$ and $170\,E_{\mathrm R}$, respectively, with variations below 2\%, where $E_{\mathrm R}=h^2/(2m\lambda_{\text{L}}^2)$ denotes the recoil energy.

The axial temperature and trap frequency can be determined by sideband spectroscopy on the $^{1}\text{S}_{0}\rightarrow{}^{3}\text{P}_{0}$ clock transition. 
At the nominal axial depth during closed-loop operation, the red and blue motional sidebands are both clearly resolved as shown in Extended Data Fig.~\ref{Sideband}. A fit using a standard thermal sideband model\citeM{Blatt2009PRA} yields an axial temperature of $T_x = \qty{4.5}{\micro\kelvin}$ and an axial trap frequency of $\nu_x=\qty{92.4}{\kilo\hertz}$, in close agreement with the calculation of \qty{100}{\kilo\hertz}.

Heating during transport is evaluated using an auxiliary pulsed diagnostic sequence. 
Atoms are transported from the loading region to three representative locations (the first Ramsey zone, the midpoint of the free-evolution region, and the second Ramsey zone), and then returned to the starting position. 
The radial temperatures extracted from time-of-flight measurements after these round-trip trajectories vary by less than 5\%, indicating negligible heating over the complete clock interrogation path.

\subsection*{Continuous atomic flux}
To quantify the steady-state atomic flux for a given lattice moving velocity, absorption imaging is used to measure the total number of atoms in a \qty{2.7}{\milli\meter}-wide window at the readout zone. In the adiabatic transport regime, the atoms move with a uniform velocity matching that of the lattice sites.
Therefore, the atomic flux is determined by dividing the measured atom number by the transit time across the probe window. 
To verify adiabatic transport, we apply a \qty{689}{\nano\meter} switching laser propagating perpendicular to the atomic beam. This laser is turned on prior to the measurement to clear the atoms from the moving lattice via resonant heating, thereby ensuring a common starting point for the atomic beam across different transport velocities. Subsequently, we switch off the laser and record the temporal evolution of the atom number at various delay times (Extended Data Fig.~\ref{Flux}). Upon normalization, all the dynamic growth profiles collapse onto a universal curve, confirming transport adiabaticity across this velocity range.

\subsection*{Magnetic field module}
The core of the magnetic field module consists of two localized magnetic fields for the spatial Ramsey pulses.
Each of the Ramsey interaction regions is defined by a pair of planar coils patterned on both sides of aluminum-nitride printed circuit boards (PCBs), configured as square spirals with a $\qty{3}{\milli\meter}\times\qty{3}{\milli\meter}$ footprint.
The paired PCBs are separated by a clear gap of \qty{2}{\milli\meter}.
The resulting magnetic field is evaluated using finite-element method (FEM) simulations and displays a quasi-sinusoidal profile (Supplementary Information) with a peak amplitude of \qty{20.5}{\gauss\per\ampere}. 
The two Ramsey coils are located at $x=\qty{2}{\milli\meter}$ and $x=\qty{20}{\milli\meter}$ and are driven independently with two stable current sources.
Here, $x=0$ is defined at the center of the 3D MOT chamber, with the 3D MOT cloud centered at $x=\qty{-20}{\milli\meter}$ (Extended Data Fig.~\ref{Lattice}).
The entire interrogation zone is enclosed in a compact permalloy shield.
Apertures are incorporated to accommodate atomic transport, optical access and efficient vacuum pumping.
Numerical simulations reveal that the shielding is strongest near the end caps and dips toward the center, yielding path-averaged shielding factors along the interrogation zone of 1,052, 860, and 164 along the atomic-beam, transverse horizontal, and vertical axes, respectively.
Offline calibration at the midpoint of the Ramsey path
using a custom-built miniature single-axis fluxgate magnetometer yields shielding factors of
1,060.1, 312.7, and 109.0
along the corresponding axes.
More details will be presented in a forthcoming publication.

\subsection*{State readout}
Upon exiting the magnetic shield, two groups of probe beams separated by \qty{1.6}{\milli\meter} simultaneously detect the populations of the $^1\mathrm{S}_0$ ground state and the $^3\mathrm{P}_0$ excited state to determine the normalized excitation probability. The former consists of a \qty{461}{\nano\meter} probe laser ($1/e^{2}$ diameter of \qty{400}{\micro\meter}, optical power of \qty{0.2}{\micro\watt}) dedicated to the readout and state-selective removal of $^1\mathrm{S}_0$ atoms. At the second detection spot, two repumping beams at \qty{679}{\nano\meter} and \qty{707}{\nano\meter} are overlapped with an identical \qty{461}{\nano\meter} probe beam to transfer $^3\mathrm{P}_0$ atoms back to the $^1\mathrm{S}_0$ state for fluorescence readout.
The fixed \qty{26}{\milli\second} transit delay between the two detection regions modestly reduces the discriminator slope while introducing negligible lock-point bias in FM spectroscopy (Supplementary Information).

In these readout zones, the magnetic field is dominated by the 3D MOT gradient field, defining a local quantization axis parallel to the atomic beam. The probe beams are linearly polarized parallel to this axis to minimize the fluorescence emission along the atomic beam path and its associated perturbations.
A telescope with an in-vacuum objective collects the fluorescence onto a 16-channel PMT array. For each atomic state, the signals from four dedicated channels are summed to determine the population. The crosstalk between two detection spots and background offset are calibrated and corrected.

\subsection*{Clock laser and noise injection}
A \qty{698}{\nano\meter} ultrastable clock laser is pre-stabilized to a 30~cm-long ultra-low-expansion cavity. 
The fractional frequency instability is projected by adding three dominant noise contributions in quadrature: calculated cavity thermal noise, vibration noise derived from measured acceleration spectra and cavity sensitivities, and combined residual amplitude modulation (RAM) and servo noise. The latter is isolated by locking two independent lasers to adjacent longitudinal modes from opposite directions and recording their out-of-loop beat-note frequency (scaled by $1/\sqrt{2}$). The resulting noise budget provides an OADEV of $1.65\times 10^{-16}$ at \qty{1}{\second}.
To quantitatively inject additional flicker noise, a synthetic signal sequence matching the target flicker noise spectrum is generated and injected into the servo controller. The induced frequency fluctuations are verified by recording the beat-note frequency against the counter-propagating laser locked to the cavity.

\subsection*{Frequency noise characterization}

\noindent\textbf{Lattice Doppler shift.} 
For the probe beam propagating along the lattice axis, atomic motion produces a Doppler shift with magnitude $|\Delta\nu_{\mathrm D}|=v_{\mathrm L}/\lambda_{\mathrm p}$, where $\lambda_{\mathrm p}$ is the probe laser wavelength. 
We phase-lock the beat signal between the lattice beams to stabilize their relative phase. By varying the locked beat frequency in interleaved self-comparisons, we measured a clock-frequency sensitivity of $0.58179(9)\,\mathrm{Hz/Hz}$ (Extended Data Fig.~\ref{Self-comparison}\textbf{a}), in close agreement with the expected value $\lambda_{\mathrm L}/(2\lambda_{\mathrm p})=0.58231$. 
An independent beat detector, located symmetrically to the in-loop detector across the MOT center, monitors the out-of-loop phase fluctuations along a distinct optical path. 
We subsequently convert these phase records into the fractional clock-frequency instability via the measured sensitivity, which remains below $2\times 10^{-19}$ for averaging times beyond \qty{1000}{\second}.

In addition, relative pointing fluctuations between the clock probe beam and the lattice axis could introduce additional Doppler-shift instability. Although the beams are carefully co-aligned using compact, mechanically stable optics within a temperature-controlled environment to minimize differential angular drift, real-time in-situ monitoring of the relative beam pointing is not implemented in the present setup. Consequently, a standalone time-resolved instability curve for this effect is not included in Fig.~\ref{fig4}\textbf{c}.

\noindent\textbf{Probe light shift.} 
The \qty{698}{\nano\meter} probe laser has a $1/e^2$ beam diameter of \qty{1150}{\micro\m} to ensure spatial homogeneity of both the Rabi frequency and the probe light shift along the atomic beam. 
Active power stabilization is employed to suppress long-term optical intensity drifts, with an independent out-of-loop photodetector monitoring real-time fluctuations.
We measured the probe light shift sensitivity to the laser power via interleaved self-comparisons. The measured frequency shifts follow the expected linear scaling with probe light intensity as shown in Extended Data Fig.~\ref{Self-comparison}\textbf{b}. 
The extracted light shift coefficient of $-26.7(1)\,\mathrm{mHz}\,(\mathrm{mW}\,\mathrm{cm}^{-2})^{-1}$ agrees with the theoretical prediction\cite{Nishida2026NC} to within $1\%$.
The resulting fractional frequency instability peaks at $6\times 10^{-19}$ around $\tau=7,000\,\mathrm{s}$, representing the dominant contribution to the evaluated long-term instability budget.
In future upgrades, this contribution could be mitigated by enhancing intensity stabilization and implementing spectroscopy with an extended interrogation time to reduce the required probe intensity.

\noindent\textbf{Zeeman shift.} 
Magnetic-field fluctuations inside the magnetic shield stem from residual external fields and the current noise in the bias coils for clock spectroscopy.
The strong magnetic shielding and active stabilization of the ambient field along the bias field direction suppress the external-field contribution to $10^{-21}$ in fractional frequency instability. 
To evaluate the contribution from current noise, we measured the sensitivity of the clock frequency to the bias coil current by interleaved self-comparisons and recorded its real-time fluctuations.
The measured frequency shifts follow the expected quadratic scaling arising from the second-order Zeeman effect as shown in Extended Data Fig.~\ref{Self-comparison}\textbf{c}.
The fitted effective coefficient of $-26.0(1)\,\mathrm{mHz\,G^{-2}}$ is substantially smaller than the uniform-field theoretical value $-233\,\mathrm{mHz\, G^{-2}}$\cite{Taichenachev2006PRL}, as the fit is parameterized by the peak value of the localized magnetic field whereas the clock shift reflects the integrated response over the spatially non-uniform field profile during Ramsey interrogation.
Accounting for the recorded current noise, we estimate a fractional frequency instability from the Zeeman shift at the $10^{-20}$ level for averaging times $\tau>10\,\mathrm{s}$.

\noindent\textbf{Density shift.} 
Bosonic $^{88}\mathrm{Sr}$ is inherently susceptible to collisional density shift via $s$-wave interactions persisting in the ultracold regime\citeM{Ido2005PRL,Lisdat2009PRL}.
To mitigate this effect, we reduce the atomic flux while retaining sufficient signal-to-noise ratio for clock readout. The average occupation is calibrated to be 1.3 atoms per lattice site during regular closed-loop operation.
Our continuous detection scheme for both ground- and excited-state populations allows us to monitor the atomic flux without interrupting the clock feedback loop. 
We stabilize the flux by applying feedback to the laser frequency of the upstream 2D blue MOT. 

Owing to the second-scale equilibration time for atomic flux stabilization, interleaved self-comparison is impractical for the sensitivity calibration of the density shift. Instead, we evaluate it through the remote clock comparison. The relative frequency shifts against the remote reference clock are recorded at various atomic flux levels (Extended Data Fig.~\ref{Self-comparison}\textbf{d}), and a linear fit is used to extract the sensitivity, yielding $-4.1\pm1.8\,\mathrm{mHz}$ for one atom per site.
The density-shift induced fractional instability is estimated to be less than $1\times 10^{-19}$ for $\tau>10\,\mathrm{s}$.

\noindent\textbf{Lattice light shift.} 
To minimize the lattice shift, an operational magic frequency is extracted using interleaved self-comparison measurements under varying lattice beam intensities at three operating frequencies (Extended Data Fig.~\ref{Self-comparison}\textbf{e}). 
The lattice beam frequency is calibrated via an optical frequency comb referenced to the \qty{698}{\nano\meter} clock laser.
The results are fitted to a global linear model of $\delta\nu=k(f-f_m)\Delta U$, yielding an operational magic frequency of $f_m=368\,554\,753(13)\,\mathrm{MHz}$, in close agreement with the previously reported values\citeM{Takano2017APE,Origlia2018PRA}.
During clock operation, the lattice laser intensities are actively stabilized and monitored with independent photodetectors, while the laser frequency is stabilized to a reference cavity.
Although the lattice laser is operated at the fitted operational magic frequency, we conservatively assume a \qty{100}{\mega\hertz} offset from the true magic frequency to account for potential residual effects. Even under this conservative bound, the lattice light shift contribution to the fractional frequency instability remains below $2 \times 10^{-19}$ for $\tau > 10\,\mathrm{s}$.

\noindent\textbf{Quantum projection noise.} 
For conventional Ramsey interrogation, the QPN is given by
\begin{equation}
\sigma_{y}(\tau)
= \frac{1}{2\pi\nu_0CT_R}
\sqrt{\frac{T_c}{N\,\tau}}
\end{equation}
at the maximum-sensitivity operating point, where $C$, $T_R$, and $T_c$ denote the fringe contrast, the Ramsey free evolution time, and the cycle time, respectively.
In our CABLE clock scheme, the clock laser is stabilized to the Ramsey fringe peak via FM spectroscopy. $N/T_c$ is mapped to the atomic flux $\Phi$. 
At the modulation depth chosen to maximize the discriminator slope, the QPN limit can be approximately formulated as (Supplementary Information)
\begin{equation}
\sigma_{y}(\tau)
= \frac{1.2}{2\pi\nu_0 CT_R\sqrt{\Phi\tau}}.
\end{equation}

During closed-loop clock operation, the \qty{698}{\nano\meter} clock-laser intensity is intentionally reduced to suppress the probe light shift. The resulting sub-optimal pulse area lowers the operating Ramsey fringe contrast to $C = 0.5$ (compared with $0.66$ under the higher-intensity interrogation in Fig.~\ref{fig2}), which is the value used in our QPN evaluation.
For the stabilized atomic flux, we estimate the QPN to be $6.7\times 10^{-18}/\sqrt{\tau/\mathrm{s}}$.

\noindent\textbf{Blackbody radiation shift.}
The ambient environment is actively temperature-controlled to provide a homogeneous and stable BBR background.
A four-wire Pt100 sensor is mounted beneath the magnetic field module. The peak-to-peak fluctuation of the temperature monitor in \qty{24}{\hour} is typically below \qty{100}{\milli\kelvin}.
To map the sensor reading ($T_{\mathrm{mon}}$) to the effective temperature along the atomic beam ($T_{\mathrm{atom}}$), a thermal model based on FEM simulations is developed, yielding the linear parametrization 
$T_{\mathrm{atom}} = 1.066\,T_{\mathrm{mon}} - 19.564$,
with both temperatures expressed in K. 
To validate the thermal model, the module is heated with various driving currents of the bias coils. The monitored temperature variations show good agreement with model predictions.
For small in-vacuum temperature fluctuations around \qty{300}{\kelvin},
combining this thermal mapping with the $^{88}\mathrm{Sr}$ atomic BBR coefficients\citeM{Middelmann2012PRL} yields an effective sensitivity of \qty{-33.42}{\milli\hertz\per\kelvin} with respect to $T_{\mathrm{mon}}$.
The BBR instability is therefore evaluated to be below $4\times10^{-19}$ over all integration timescales.

\noindent\textbf{Detection noise.}
The detection noise is evaluated by recording the background error signal noise with the clock laser far detuned from atomic resonance. Converting the noise amplitude via the discriminator slope yields an equivalent fractional frequency instability of $2\times 10^{-17}/\sqrt{\tau/\mathrm{s}}$.

\noindent\textbf{Stray-light shift.}
Stray light from the \qty{461}{\nano\meter} state-readout beams and the \qty{689}{\nano\meter} 3D red MOT beams near the clock interrogation zone can induce additional atom loss and AC Stark shifts; fluctuations in their intensities can therefore contribute to the clock frequency instability.
The \qty{461}{\nano\meter} readout lasers are observed to reduce the lattice trapping lifetime $T_{\mathrm{trap}}$ from \qty{13.5(2)}{\second} to \qty{12.8(2)}{\second}, whereas all other laser beams supporting the steady-state 3D red MOT have no discernible effect.

Within a simplified two-level model, this lifetime reduction corresponds to an extra atom-loss rate of $\Delta\gamma_{\mathrm{loss}} = T_{\mathrm{on}}^{-1} - T_{\mathrm{off}}^{-1} \approx \Delta T_{\mathrm{trap}} / T_{\mathrm{trap}}^2$.
Taking the effective atom-loss probability per scattered photon as $2E_{\mathrm{R}}^{461}/U_0$, where $U_0$ is the lattice trap depth and $E_{\mathrm{R}}^{461}$ denotes the recoil energy associated with a \qty{461}{\nano\meter} photon, yields an upper bound on the photon scattering rate of $\Gamma_{\mathrm{sc}} = \Delta\gamma_{\mathrm{loss}} U_0 / (2E_{\mathrm{R}}^{461})$.
For a laser detuning $\delta$ from the $^1\mathrm{S}_0 \to {}^1\mathrm{P}_1$ resonance and natural linewidth $\Gamma$ (both in linear frequency), the resulting clock-transition light shift is
\begin{equation}
\Delta\nu = -\frac{1}{2\pi}\frac{\delta}{\Gamma}\frac{\Delta\gamma_{\mathrm{loss}} U_0}{2E_{\mathrm{R}}^{461}}.
\end{equation}
At a trap depth of $U_0 = \qty{35}{\micro\kelvin}$ and a conservative detuning of \qty{10}{\mega\hertz}, the \qty{461}{\nano\meter} stray light produces an estimated frequency shift of approximately \qty{7}{\milli\hertz}. With a residual intensity instability of 0.1\% after active stabilization, this corresponds to a negligible fractional frequency instability of $2\times 10^{-20}$.

For \qty{689}{\nano\meter} stray light, no measurable reduction in trapping lifetime is observed. However, this does not rule out a residual light shift due to the weak transition amplitude. Furthermore, the complex frequency modulation applied to the MOT beams and the uncertain scattering geometry along the atomic beam make exact analytical modeling challenging. We therefore do not establish a standalone estimate for this contribution.

\noindent\textbf{Other systematics.}
The electrically grounded magnetic shield effectively attenuates external electric fields, and under stable vacuum conditions, temporal fluctuations of the DC Stark shift are expected to make a negligible contribution to the long-term frequency instability.
The instability contribution from background-gas collisions is bounded below $2\times 10^{-19}$ over \qty{24}{\hour} by monitoring variations in the lattice trapping lifetime\citeM{Alves2019}.

\subsection*{Tidal redshift}
Over the \qty{430}{\kilo\meter} baseline between Hefei and Shanghai,
the differential tidal redshift between the two clock sites is dominated by solid Earth tides and ocean tide loading (OTL). Other time-variable redshift effects such as solid Earth pole tides, atmospheric tides, and non-tidal mass redistributions typically contribute below $5\times10^{-19}$ and are thus negligible in this experiment\citeM{Voigt2016M}. Solid Earth tidal potentials are computed using the HW95 harmonic catalog\citeM{Hartmann1995GRL} in accordance with the IERS Conventions (2010)\citeM{Petit2010IERS}. The OTL contributions are calculated using the SPOTL software package by convolving the FES2022b ocean-tide atlas \citeM{Agnew2012SPOTL,CNES2024FES2022}. The resulting tidal constituents are then harmonically synthesized to obtain the time-variable OTL corrections.
The clock comparison data are subsequently corrected on a point-by-point basis.

\vspace{\baselineskip}
\noindent\textbf{Funding.}
This work is supported by the National Natural Science Foundation of China (Nos. 12204464, 92476001, and T2125010); 
the Quantum Science and Technology-National Science and Technology Major Project (Nos. 2021ZD0300105, 2021ZD0300106, 2021ZD0300902, 2021ZD0300903 and 2021ZD0300904); %
the Strategic Priority Research Program of the Chinese Academy of Sciences (Nos. XDA0520101, XDA0520103 and XDB35000000); %
the Hefei National Facility for Quantum Precision Measurement (https://cstr.cn/31140.02.HQPM); %
the Independent Deployment Project of HFNL (Nos. ZB2025010100 and ZB2025010400); %
the Anhui Initiative in Quantum Information Technologies (Nos. AHY010100 and AHY040200); %
the Shanghai Municipal Science and Technology Major Project (No. 2019SHZDZX01); %
the Scientific Research Innovation Capability Support Project for Young Faculty (No. ZYGXQNJSKYCXNLZCXM-I26); 
and the New Cornerstone Science Foundation. 


\vspace{\baselineskip}
\noindent\textbf{Data availability.} The data that support the findings of this study are available from the corresponding authors upon reasonable request.

\vspace{\baselineskip}
\noindent\textbf{Use of AI tools.} AI-based tools were used to assist with manuscript preparation and data processing; all outputs were independently reviewed and verified by the authors, who take full responsibility for the content of this work.

\vspace{\baselineskip}
\noindent\textbf{Competing interests.} The authors declare no competing interests.

\vspace{\baselineskip}
\noindent\textbf{Supplementary Information} is available for this paper.

\renewcommand{\refname}{Methods References}


\clearpage
\setcounter{figure}{0}                        
\renewcommand{\figurename}{Extended Data Fig.}

\clearpage
\begin{figure*}[htbp]
    \centering
    \includegraphics[width=1\textwidth]{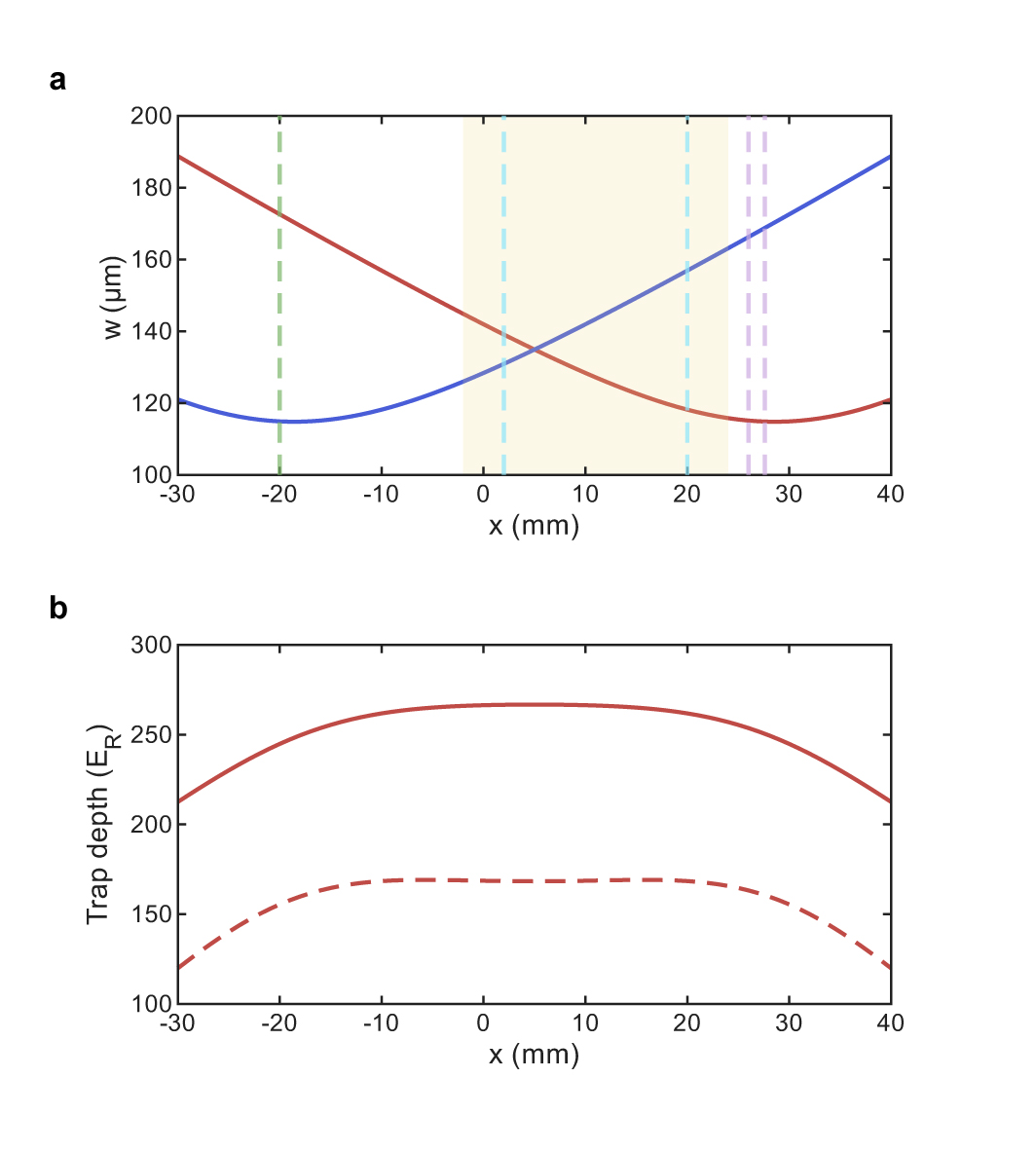}
    \caption{Distribution of effective lattice beam waists ($w=\sqrt{w_zw_y}$) and trap depths. \textbf{a}, Beam waist profiles of the two lattice beams along the transport path. Vertical dashed lines indicate key representative positions: 3D MOT center (green), Ramsey pulse centers (cyan), and two \qty{461}{\nano\meter} detection lasers (purple). The shaded region denotes the magnetic shield boundary. \textbf{b}, Calculated axial (solid line) and radial (dashed line) lattice trap depths along the transport path at \qty{5}{\watt} laser power of each lattice beam.}
    \label{Lattice}
\end{figure*}

\clearpage
\begin{figure*}[htbp]
    \centering
    \includegraphics[width=1\textwidth]{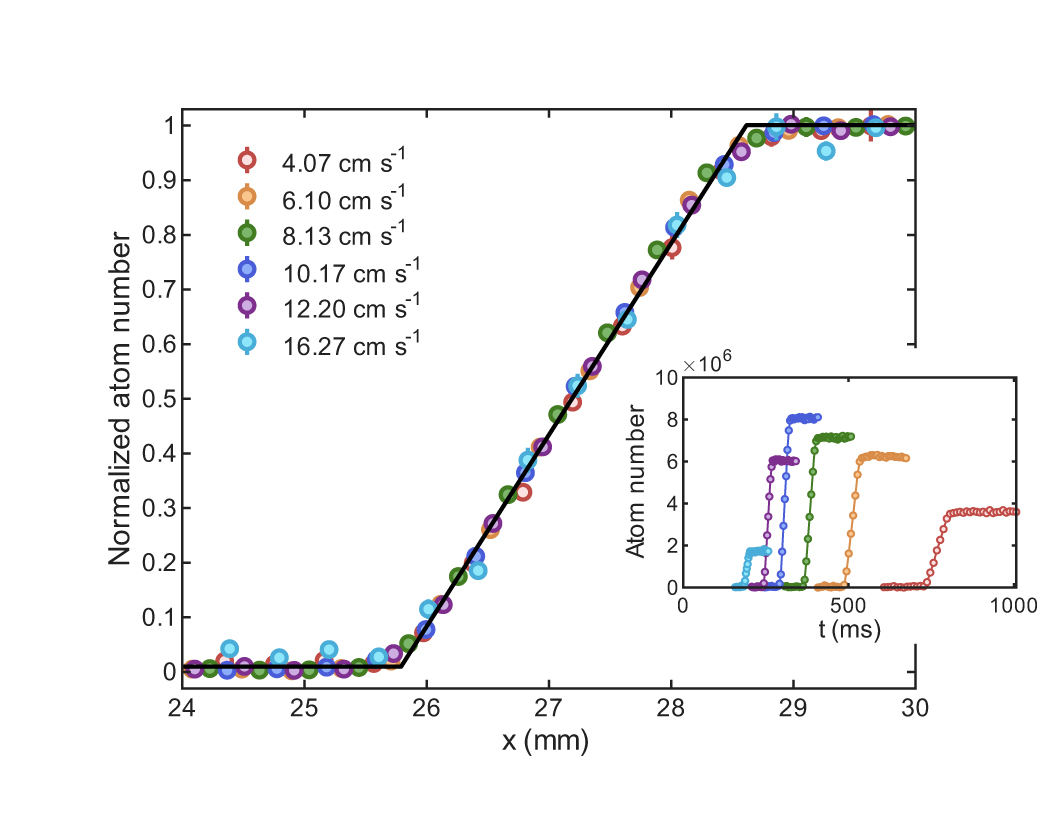}
    \caption{Dynamics of adiabatic atomic transport. The inset shows the time evolution of the measured atom number in the readout window at various transport velocities. Upon rescaling the horizontal axis by $v\cdot t$ and normalizing the atom number, all curves collapse onto a universal linear growth trend (black line). The error bars denote the s.e.m. and are not visible when smaller than the data markers.}
    \label{Flux}
\end{figure*}

\clearpage
\begin{figure*}[htbp]
    \centering
    \includegraphics[width=1\textwidth]{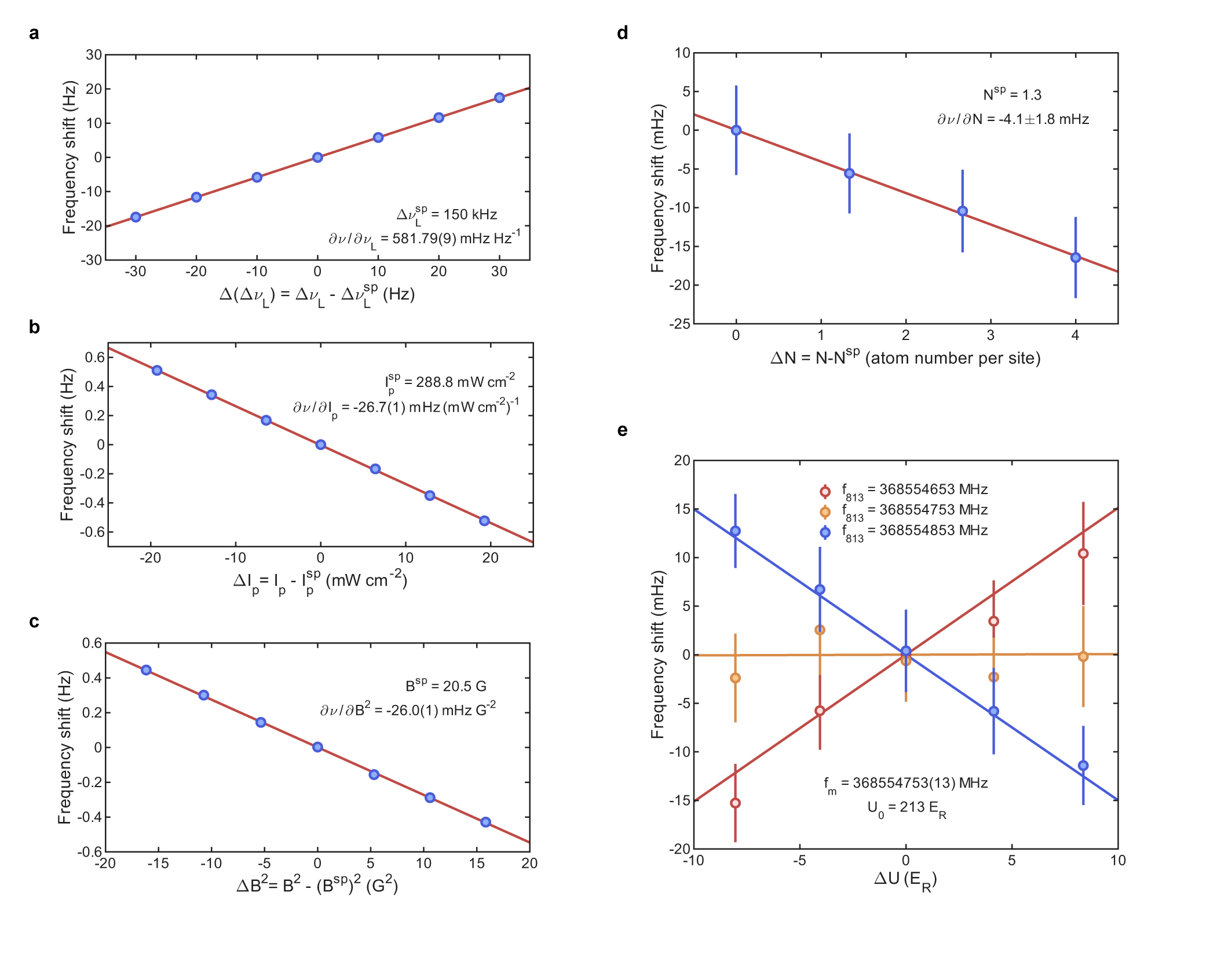}
    \caption{Sensitivity coefficient calibrations. \textbf{a}, Moving-lattice Doppler shift. \textbf{b}, Probe light shift. \textbf{c}, Zeeman shift, where $B$ denotes the peak magnetic field. \textbf{d}, Density shift. \textbf{e}, Lattice light shift. In \textbf{a}--\textbf{d}, linear fits are used to extract the coefficients. In \textbf{e}, a global fit to a linear model of $\delta\nu =k (f-f_m)\Delta U$ is applied to extract the operational magic frequency $f_m$, which is used as the operating point during closed-loop operation. Other reference operating parameters (corresponding to the closed-loop clock setpoints, superscript `sp') and extracted fit values are indicated in the respective panels. The error bars denote the s.e.m. and are not visible when smaller than the data markers.}
    \label{Self-comparison}
\end{figure*}

\clearpage
\begin{figure*}[htbp]
    \centering
    \includegraphics[width=1\textwidth]{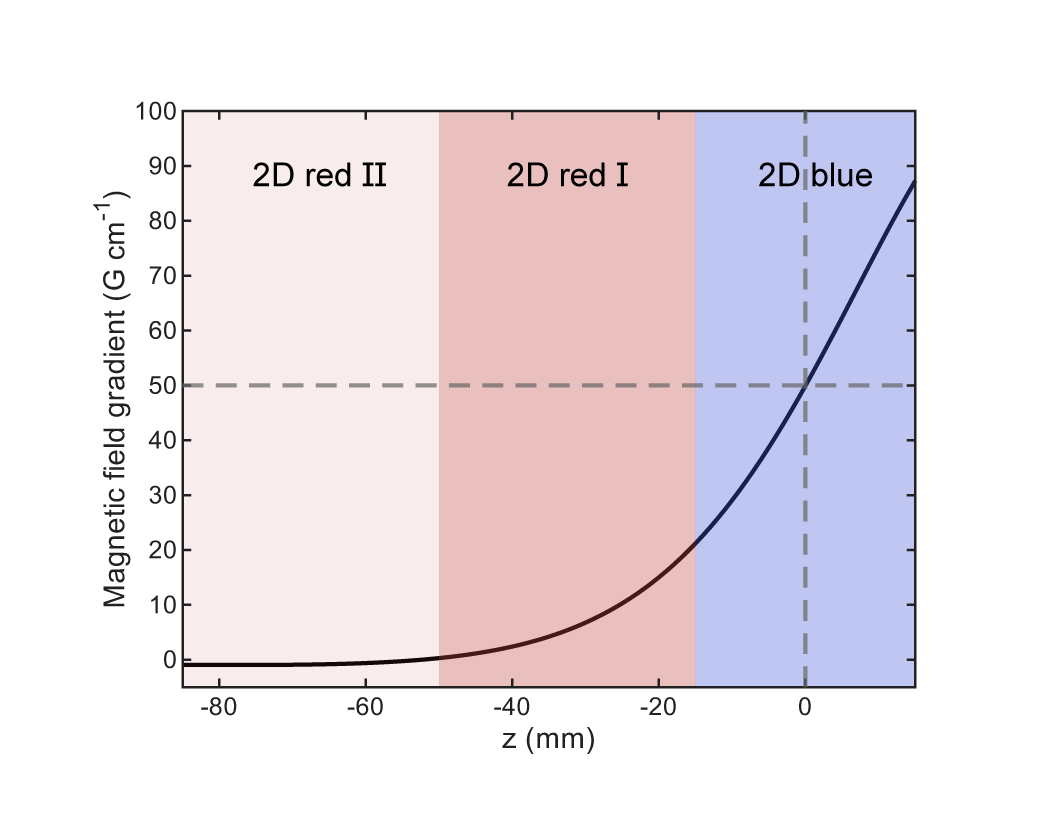}
    \caption{Simulated magnetic field gradient profile along the vertical axis of the 2D MOT chamber. Shaded regions denote the three cooling stages, with the dashed lines marking the blue beam center and the corresponding gradient. The laser beams for stages 2D red I and 2D red II slightly overlap to optimize cooling efficiency.}
    \label{B_Profile}
\end{figure*}

\clearpage
\begin{figure*}[htbp]
    \centering
    \includegraphics[width=1\textwidth]{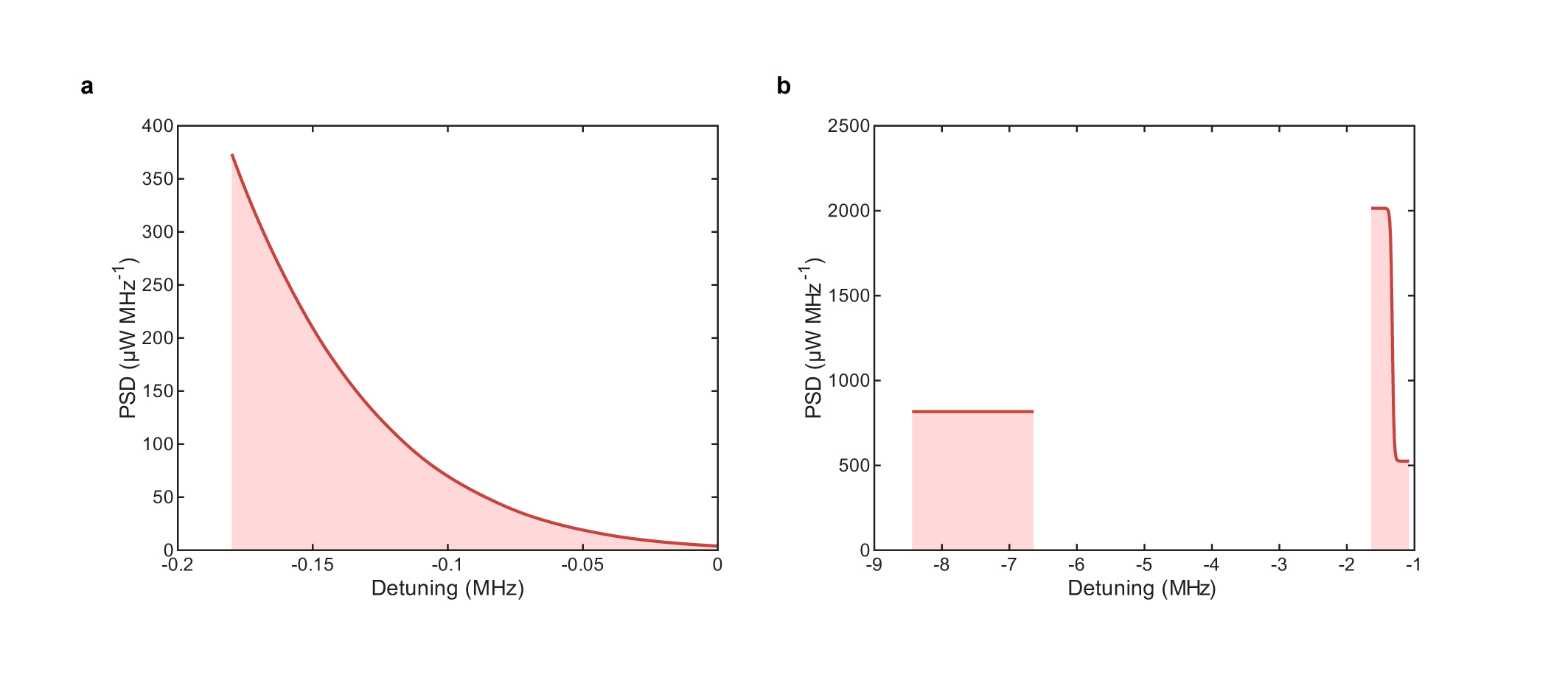}
    \caption{Optical power spectrum of the 3D MOT beams. \textbf{a}, Horizontal beams, each with a total optical power of \qty{17.8}{\micro\watt}. \textbf{b}, Vertical beam with a total optical power of \qty{2.2}{\milli\watt}.}
    \label{RF_Spectrum}
\end{figure*}

\clearpage
\begin{figure*}[htbp]
    \centering
    \includegraphics[width=1\textwidth]{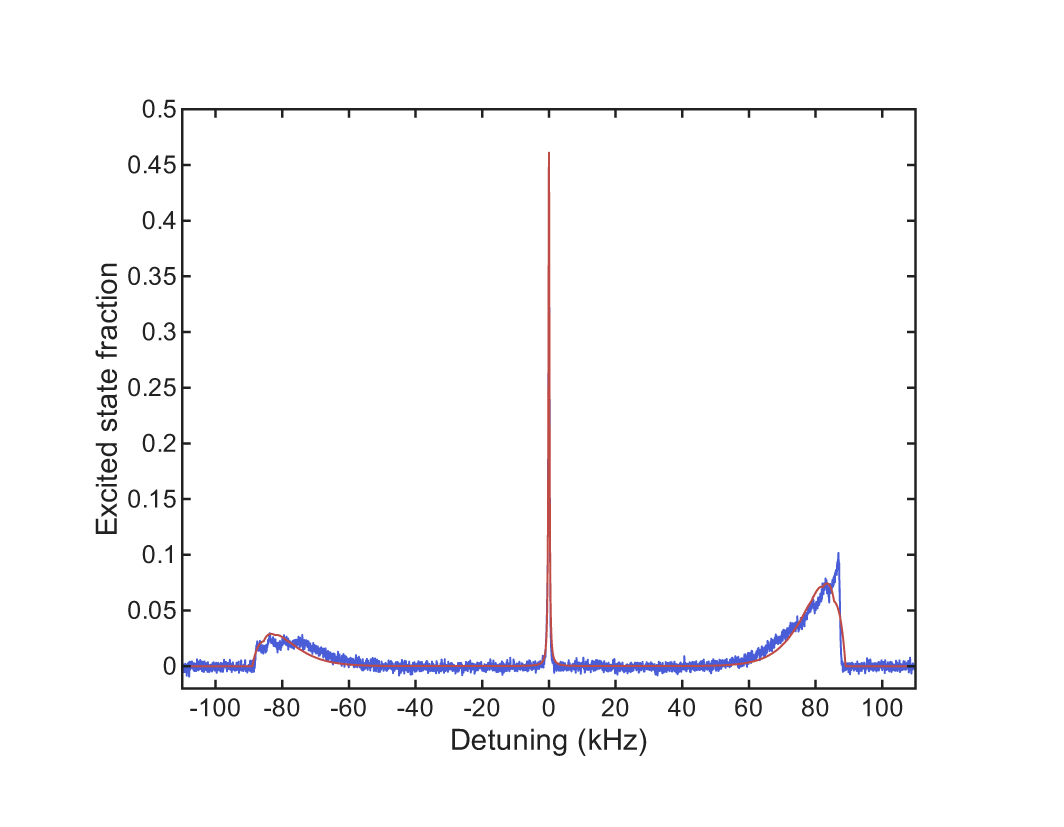}
    \caption{Sideband clock spectroscopy under nominal closed-loop operating conditions. A fit (red line) using a standard thermal sideband model yields an axial trap frequency of $\nu_x = \qty{92.4}{\kilo\hertz}$, together with axial and radial temperatures of \qty{4.5}{\micro\kelvin} and \qty{5}{\micro\kelvin}, respectively.}
    \label{Sideband}
\end{figure*}


\end{document}


\linenumbers
\title[Article Title]{Supplementary Information: A continuous atomic-beam optical lattice clock with no dead time}
\author[1,2]{\fnm{Yang}\sur{Zhang}}
\equalcont{These authors contributed equally to this work.}
\author[1,2]{\fnm{Qucheng}\sur{Miao}}
\equalcont{These authors contributed equally to this work.}
\author[1,2]{\fnm{Chonghang}\sur{Chen}}
\equalcont{These authors contributed equally to this work.}
\author[1,2,3]{\fnm{Yu-Chen}\sur{Zhang}}
\author[1,2,3]{\fnm{Xiang}\sur{Zhang}}
\author[2,3]{\fnm{Lei}\sur{Hou}}
\author[2,4]{\fnm{Fa-Xi}\sur{Chen}}
\author[1,2,3]{\fnm{Wen-Xuan}\sur{Song}}
\author[2,3]{\fnm{Jian-Yu}\sur{Guan}}
\author[1,2]{\fnm{Pei-Ru}\sur{Dong}}
\author[1,2,3]{\fnm{De-Quan}\sur{Kong}}
\author[1,2,3]{\fnm{Jia-Hao}\sur{Zhang}}
\author[1,2,3]{\fnm{Long-Fei}\sur{Liao}}
\author[1,2,3]{\fnm{Yu-Lin}\sur{Zhu}}
\author[2,3]{\fnm{Xing-Yang}\sur{Cui}}
\author[1,2,3]{\fnm{Ping}\sur{Xu}}
\author[2,3]{\fnm{Peng}\sur{Liu}}
\author[1,3]{\fnm{Jie}\sur{Li}}
\author[1,2,3]{\fnm{Xiao}\sur{Jiang}}
\author[2,4]{\fnm{Hua-Qing}\sur{Zhang}}
\author[2,3]{\fnm{Shao-Mao}\sur{Wang}}
\author[4]{\fnm{Li-Bo}\sur{Li}}
\author[1,2,3]{\fnm{Qi}\sur{Shen}}
\author[1,2,3]{\fnm{Sheng-Kai}\sur{Liao}}
\author[1,2,3]{\fnm{Juan}\sur{Yin}}
\author[1,2,3]{\fnm{Cheng-Zhi}\sur{Peng}}
\author[1,2,3,4]{\fnm{Qiang}\sur{Zhang}}
\author[1,2,3]{\fnm{Hai-Feng}\sur{Jiang}}
\author[1,2,3]{\fnm{Han-Ning}\sur{Dai}}
\author[1,2]{\fnm{Xiang-Pei}\sur{Liu}}
\author[1,2,3,5]{\fnm{Yu-Ao}\sur{Chen}}
\author[1,2,3]{\fnm{Jian-Wei}\sur{Pan}}

\affil[1]{Hefei National Research Center for Physical Sciences at the Microscale and School of Physical Sciences, University of Science and Technology of China, Hefei, China}
\affil[2]{Hefei National Laboratory, University of Science and Technology of China, Hefei, China}
\affil[3]{Shanghai Research Center for Quantum Sciences and CAS Center for Excellence in Quantum Information and Quantum Physics, University of Science and Technology of China, Shanghai, China}
\affil[4]{Jinan Institute of Quantum Technology and CAS Center for Excellence in Quantum Information and Quantum Physics, University of Science and Technology of China, Jinan, China}
\affil[5]{New Cornerstone Science Laboratory, School of Emergent Technology, University of Science and Technology of China, Hefei, China}

\maketitle

\section{Velocity measurements of the falling atomic beam}
The longitudinal velocity distribution of the falling atomic beam entering the 3D MOT chamber is reconstructed from a time-resolved fluorescence measurement.
Two resonant \qty{461}{\nano\metre} probe beams, split from a common laser source and separated by a vertical distance of $L = \qty{25}{\milli\metre}$, perpendicularly intersect the falling atomic beam symmetrically with respect to the horizontal plane of the MOT.
The upper beam functions as an optical shutter that depletes the incoming atomic flux, while the lower beam serves as the fluorescence probe. 
The shutter beam intensity is tuned to ensure complete extinction of the atomic flux reaching the lower detection region when both beams are active.
Both beams are shaped into elliptical profiles with dimensions of approximately $\qty{4}{\milli\metre}\times\qty{1}{\milli\metre}$ (horizontal $\times$ vertical), providing high fluorescence collection efficiency while maintaining adequate spatial resolution. 

When the atomic beam reaches a steady state, the probe beams are activated for a short interval to extinguish atoms in the region between the two beams while leaving the atomic flux above the upper shutter unperturbed.
Then the probe beams are switched off at $t=0$, allowing the unperturbed atomic beam to propagate ballistically downward under gravity. We record the fluorescence signal at various delay times $t$ using a camera with a \qty{100}{\micro\second} exposure time.
The fluorescence signal $S(t)$ only originates from the atoms with initial velocities exceeding a critical threshold given by
\begin{equation}
v_c(t)=\frac{L}{t}-\frac{1}{2}gt,
\end{equation}
where $g$ is the gravitational acceleration.
Assuming a longitudinal velocity distribution $f(v)$, we have 
\begin{equation}
S(t)\propto\int_{v_c(t)}^{\infty}f(v)\,\mathrm{d}v.
\end{equation}
Differentiating $S(t)$ with respect to time gives
\begin{equation}
\frac{\mathrm{d}S(t)}{\mathrm{d}t}\propto -f(v_c(t))\cdot \frac{\mathrm{d}v_c(t)}{\mathrm{d}t}=f(v_c(t))\left(\frac{L}{t^2}+\frac{g}{2}\right).
\end{equation}
The velocity distribution $f(v)$ is directly reconstructed from the dynamic growth rate of the fluorescence signal according to
\begin{equation}
f(v_c(t))\propto\frac{\mathrm{d}S(t)/\mathrm{d}t}{L/t^2+g/2}.
\end{equation}

\begin{figure*}[htbp]
    \centering
    \includegraphics[width=1\textwidth]{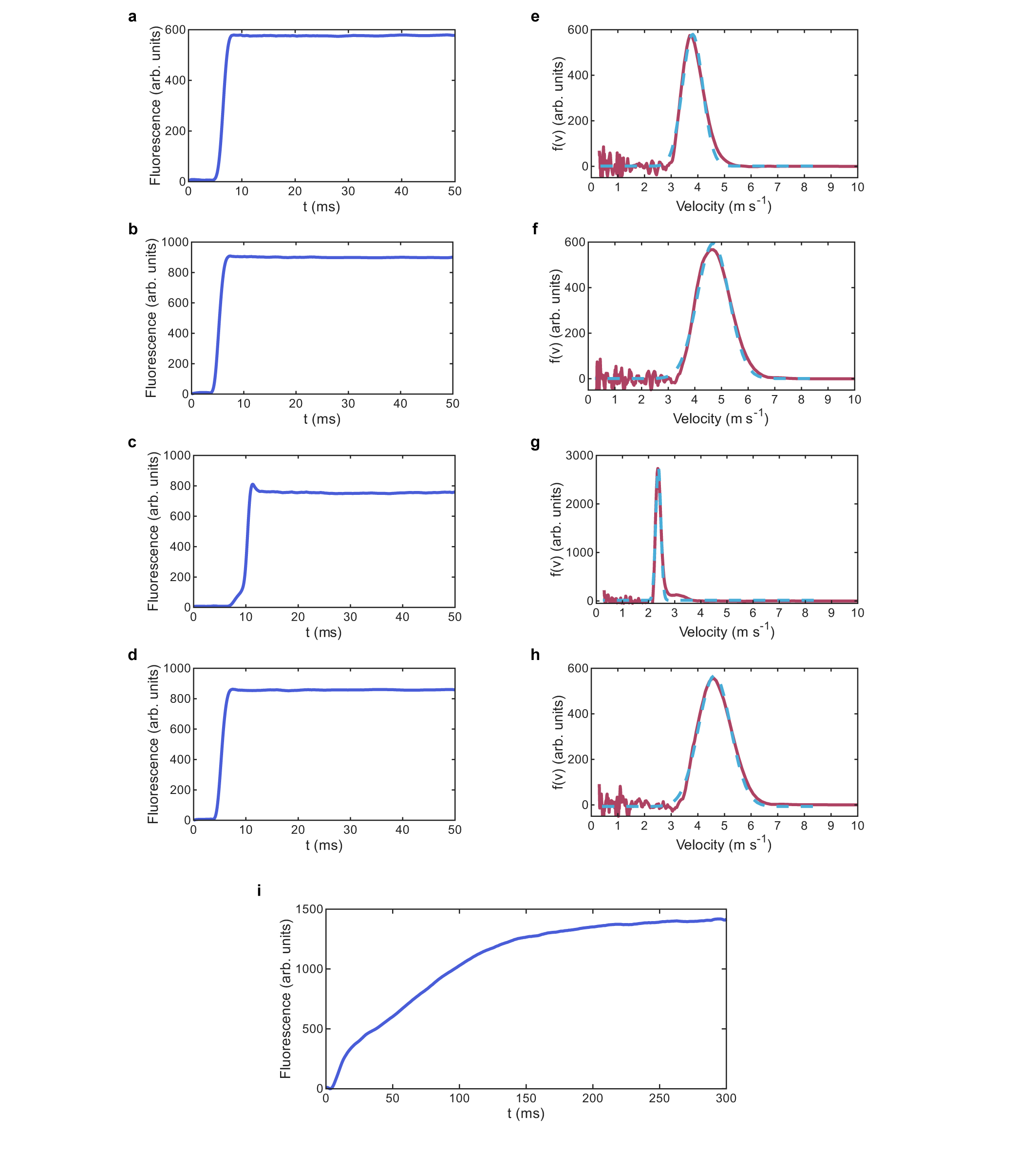}
    \caption{Velocity measurements of the falling atomic beam. \textbf{a--d}, Dynamical growth of the fluorescence under various configurations. \textbf{a}, free fall with the plug beams and vertical MOT beam disabled; \textbf{b}, plug beams enabled; \textbf{c}, plug beams and vertical MOT beam with the far-detuned modulation band enabled; and \textbf{d}, plug beams and vertical MOT beam with the near-resonant modulation band enabled. \textbf{e--h}, Longitudinal velocity distributions reconstructed from \textbf{a--d}. The solid magenta curves show the reconstructed distributions, and the dashed light-blue curves are Gaussian fits used to extract empirical central velocities and their Gaussian widths, which are \qty{3.8}{\metre\per\second}, \qty{4.7}{\metre\per\second}, \qty{2.4}{\metre\per\second}, and \qty{4.6}{\metre\per\second} and \qty{0.4}{\metre\per\second}, \qty{0.6}{\metre\per\second}, \qty{0.1}{\metre\per\second}, and \qty{0.6}{\metre\per\second} for \textbf{e--h}, respectively. \textbf{i}, Fluorescence dynamics when the plug beams and vertical MOT beam with both the far-detuned and near-resonant modulation bands are enabled. The extended growth indicates the formation of a slowly moving or trapped atomic population. No velocity distribution is reconstructed for this condition because the near-resonant photon-scattering force invalidates the ballistic propagation model.}
    \label{fig.s1}
\end{figure*}

Figure~\ref{fig.s1} shows the fluorescence measurements (\textbf{a}--\textbf{d} and \textbf{i}) and the derived velocity distributions (\textbf{e}--\textbf{h}) under various configurations. 
A Savitzky--Golay (S--G) filter is applied to suppress numerical differentiation noise.
With \qty{461}{\nano\metre} plug beams and the \qty{689}{\nano\metre} vertical MOT beam disabled, the atomic beam has a central velocity of \qty{3.8}{\metre\per\second}  (Fig.~\ref{fig.s1}\textbf{e}).
Activating the plug beams further increases the central velocity to \qty{4.7}{\metre\per\second} as a result of the downward radiative scattering force (Fig.~\ref{fig.s1}\textbf{f}). 
Given the \qty{14}{\milli\metre} diameter of the 3D red MOT beam and a saturated radiative deceleration of $15.8\,g$, the conventional capture velocity limit is estimated as $v_{\text{cap}}=\sqrt{2a_{\mathrm{max}}\times 1.5D}\approx\qty{2.6}{\metre\per\second}$, underscoring the necessity of additional laser deceleration prior to MOT loading.

Upon applying the far-red-detuned modulation band of the vertical MOT beam with a circular polarization opposite to that used for 3D MOT cooling and trapping, the central velocity significantly decreases to \qty{2.4}{\metre\per\second} with a narrow spread of \qty{0.1}{\metre\per\second} (Fig.~\ref{fig.s1}\textbf{g}). This deceleration does not take place within the central 3D MOT magnetic field gradient. Instead, it proceeds via a mechanism similar to a Zeeman slower in the outer region of the anti-Helmholtz coils, beyond the axial field extremum and prior to entry into the 3D MOT, where the magnetic field gradient reverses sign. Using the opposite circular polarization in this region allows the large red detuning to decelerate the incoming atoms effectively, while the normal operation of the 3D MOT remains unaffected. In contrast, the vertical MOT beam with only the near-resonant modulation band shows no discernible deceleration (Fig.~\ref{fig.s1}\textbf{h}).
When both modulation bands are applied, the dynamic growth of the
fluorescence signal extends dramatically to the scale of hundreds of milliseconds, signifying efficient MOT capture. Under this condition, the free-flight velocity reconstruction protocol becomes infeasible owing to the strong near-resonant scattering forces acting on the atoms between the two \qty{461}{\nano\metre} probe beams.

\begin{figure*}[htbp]
    \centering
    \includegraphics[width=1\textwidth]{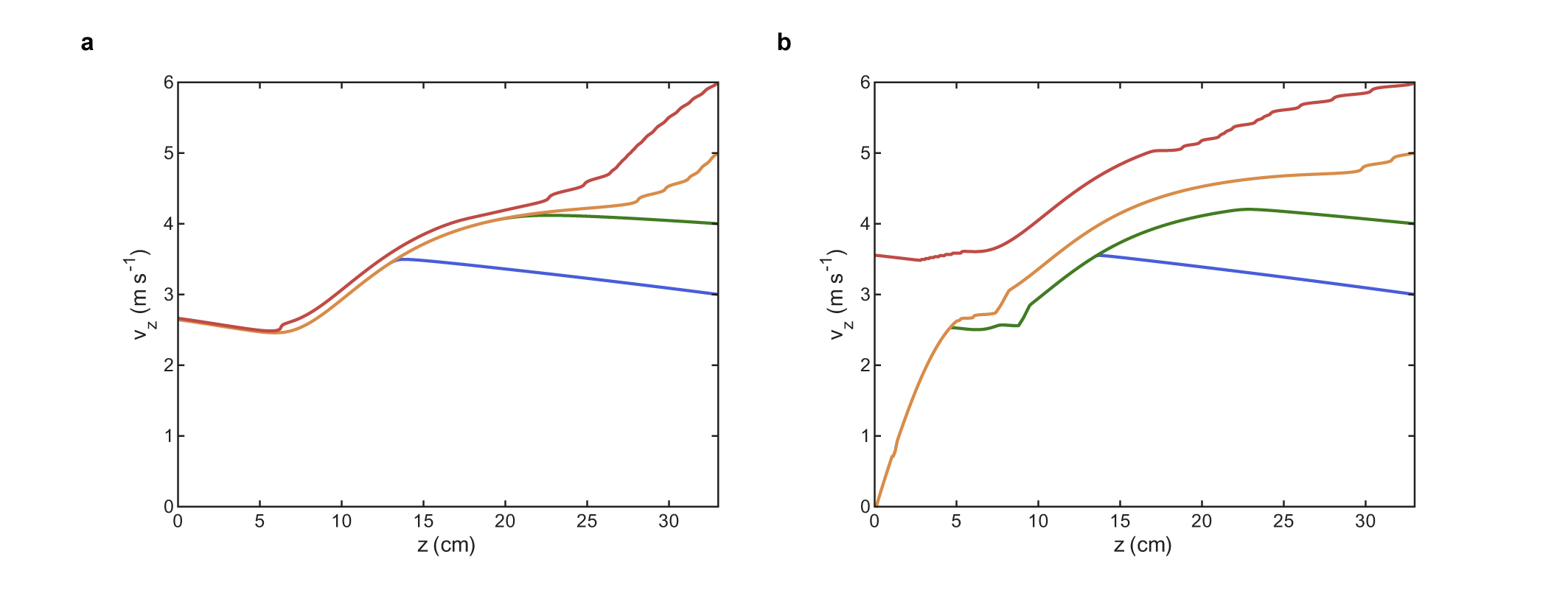}
    \caption{Simulated deceleration of the incident atomic beam by the vertical 3D MOT beam. Simulated vertical velocity $v_z$ as a function of position $z$ for atoms incident with initial velocities of \qty{6}{\metre\per\second}, \qty{5}{\metre\per\second}, \qty{4}{\metre\per\second} and \qty{3}{\metre\per\second}, shown in red, orange, green and blue, respectively. The atoms propagate from positive $z$ towards the 3D MOT center defined as $z=0$. \textbf{a}, Trajectories calculated with only the far-detuned modulation band enabled. The final acceleration is attributed to gravity.
    \textbf{b}, Trajectories calculated with both the far-detuned and near-resonant modulation bands enabled. The far-detuned band provides the initial pre-deceleration, after which the near-resonant band produces further deceleration for atoms entering its capture range near the MOT center. The magnetic-field profile, optical powers, frequency modulation and polarization components used in the simulations are set to their experimental values.}
    \label{fig.s2}
\end{figure*}

The underlying capture mechanism is well supported by numerical simulations of the atomic trajectories using the simulated magnetic-field profile and the measured power spectrum of the vertical MOT beam (Fig.~\ref{fig.s2}).
With the far-detuned modulation band alone, atoms can be decelerated to \qty{2.7}{\metre\per\second} from a wide range of initial velocities, in good agreement with the measured value of \qty{2.4}{\metre\per\second}.
With both modulation bands enabled, atoms can be further decelerated and finally trapped in the MOT center.


\section{Simulations of spatial Ramsey spectroscopy}

\begin{figure*}[htbp]
    \centering
    \includegraphics[width=1\textwidth]{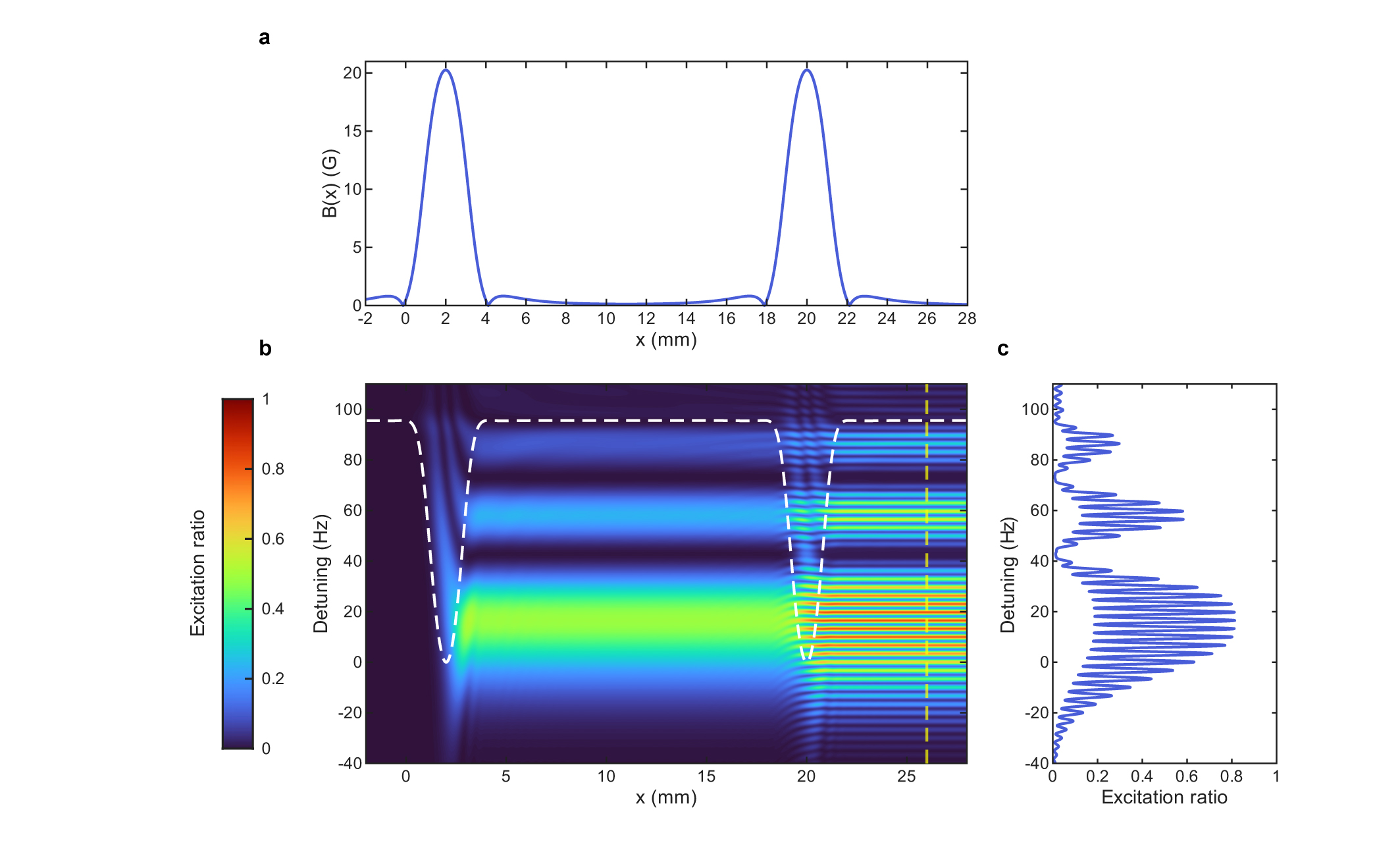}
    \caption{\textbf{a}, Magnetic field profile in the clock interrogation and readout zones. \textbf{b}, Excited-state population $P_e$ as a function of position and detuning referenced to the resonance frequency at the maximum magnetic field. The white dashed curve denotes the position-dependent local resonance. \textbf{c}, Excited-state population spectrum obtained at the readout spot (indicated by the yellow dashed line in \textbf{b}). The excitation dynamics are described by a dissipative master equation and numerically evaluated by stepwise propagation of the equivalent optical Bloch equations along the spatially varying magnetic-field profile.}
    \label{fig.s3}
\end{figure*}

The atomic dynamics underlying the Ramsey spectrum are governed by the two-level master equation 
\begin{equation}
\dot{\hat{\rho}}=-\frac{i}{\hbar}[\hat{H},\hat{\rho}]+\frac{\gamma}{2}\left(\hat{\sigma}_z\hat{\rho}\hat{\sigma}_z-\hat{\rho}\right),
\end{equation}
where the dephasing rate $\gamma$ is introduced to phenomenologically describe the finite fringe contrast.
We numerically solve this equation along the atomic trajectory using realistic experimental parameters, including the simulated spatial profiles of the two localized magnetic-field regions with Lorentzian-like boundaries (Fig.~\ref{fig.s3}\textbf{a}).
Figure~\ref{fig.s3}\textbf{b} shows the calculated spatial evolution of the excited-state population under different clock laser detunings. Zero detuning is referenced to the Zeeman-shifted resonance at the peak bias magnetic field. Specifically, the spectrum at the readout spot is presented in Fig.~\ref{fig.s3}\textbf{c}, displaying a pronounced asymmetric envelope.
This can be qualitatively understood as follows. 
Owing to the negative quadratic Zeeman shift, the effective resonance frequency varies along the spatially inhomogeneous magnetic field profile. Consequently, when the clock laser is blue-detuned relative to the peak-field resonance, atoms encounter localized resonance conditions at the magnetic field boundaries during transport, undergoing additional resonant excitation.

\section{Frequency modulation spectroscopy}
To continuously lock the clock laser to the central fringe peak, we implement frequency modulation (FM) spectroscopy by applying a phase modulation $\phi(t) = A_{\mathrm m} \sin(2\pi f_{\mathrm m} t)$ to the clock laser, 
where $A_{\mathrm m}$ and $f_{\mathrm m}$ are the phase-modulation amplitude and frequency. The measured excited-state fraction is demodulated at $f_{\mathrm m}$ and low-pass filtered to generate the error signal for feedback.

The essential response can be understood in the limit of two short Ramsey pulses separated by a free-evolution time $T_{\mathrm R}$. 
For an atom crossing the center of the second Ramsey interaction region at time $t$, the modulation-induced phase difference between the two interactions is
\begin{equation}
\Delta\phi_{\mathrm m}(t)=\phi(t)-\phi(t-T_{\mathrm R})=2A_{\mathrm m}\sin(\pi f_{\mathrm m}T_{\mathrm R})\cos\!\left[2\pi f_{\mathrm m}\left(t-\frac{T_{\mathrm R}}{2}\right)\right].
\label{eq:theta}
\end{equation}
We therefore define the effective differential phase-modulation amplitude as $ \beta = 2 A_{\mathrm m} \sin(\pi f_{\mathrm m} T_{\mathrm R}) $. Neglecting phase accumulation within each short interaction, the ideal excitation fraction is
\begin{equation}\label{eq:P_e}
P(t)=\frac{1}{2}\left\{1+C\cos\!\left[2\pi\Delta T_{\mathrm R}+\Delta\phi_{\mathrm m}(t)\right]\right\},
\end{equation}
where $\Delta$ is the laser detuning and $C$ is the Ramsey-fringe contrast. 
After demodulation and low-pass filtering, we have the error signal and the discriminator slope as
\begin{equation}
e(\Delta)=-G_{\mathrm d}J_1(\beta)\sin(2\pi\Delta T_{\mathrm R}),\qquad K=\left.\frac{\partial e}{\partial\Delta}\right|_{\Delta=0}=-2\pi G_{\mathrm d}T_{\mathrm R} J_1(\beta),
\end{equation}
where $J_1$ is the first-order Bessel function of the first kind and $G_{\mathrm d}$ includes the detection gain and demodulation normalization. In this limit, the response vanishes at $f_{\mathrm m}=n/T_{\mathrm R}$, when both interactions sample the same modulation phase. 
The discriminator slope is maximized at $|\beta|\simeq1.84$, which can be achieved with $f_{\mathrm m}=(n+1/2)/T_{\mathrm R}$ and $A_{\mathrm m}=0.92$.

\begin{figure*}[htbp] 
\centering
\includegraphics[width=1\textwidth]{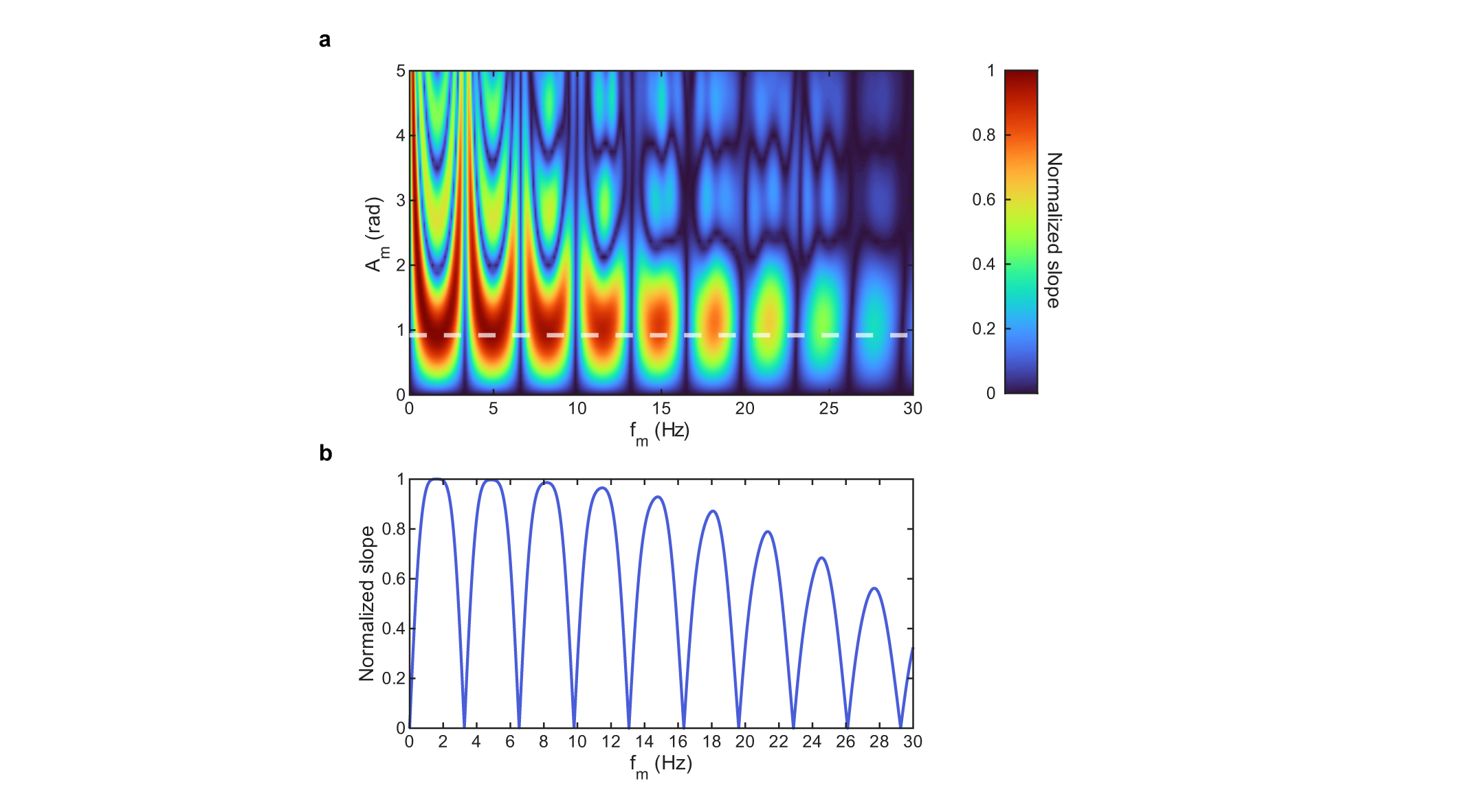}
\caption{Dependence of the discriminator slope on the modulation parameters in FM spectroscopy. \textbf{a}, Two-dimensional scan of the discriminator slope as a function of the modulation frequency $f_{\mathrm{m}}$ and the modulation amplitude $A_{\mathrm{m}}$. \textbf{b}, One-dimensional frequency profile extracted as a cross-section at $A_{\mathrm{m}} = 0.92$.
}
\label{fig.s4}
\end{figure*}

In practice, the high-frequency modulation response is averaged and consequently attenuated over the finite interaction window, particularly in our system where both the detuning and coupling strength vary spatially along the atomic trajectory due to the magnetic field profile.
To evaluate this effect, we numerically simulate the state evolution with phase modulation applied to the clock laser and extract the resulting error signal using realistic experimental parameters. 
In the demodulation process, a fixed reference amplitude is used while the demodulation phase is individually optimized for each modulation condition to yield the maximum discriminator slope.
Figure~\ref{fig.s4}\textbf{a} shows the calculated discriminator slope of the central fringe peak as a function of modulation frequency and amplitude.
In particular, a cross-section at $A_{\mathrm m}=0.92$ is presented in Fig.~\ref{fig.s4}\textbf{b}. The slope is locally maximized at $f_{\mathrm m}=(n+1/2)/T^{\prime}_{\mathrm R}$ with the peak magnitude decreasing progressively for higher lobes. 
According to the measured spectral width in Fig.~2\textbf{c} of the main text, an effective spacing $1/T^{\prime}_{\mathrm R}=\qty{3.26}{\hertz}$ is phenomenologically defined. We therefore choose $f_{\mathrm m}=\qty{8.15}{\hertz}$ to balance the feedback loop bandwidth and the detection signal-to-noise ratio. With the servo setpoint at zero, the lock point lies \qty{1.16}{\milli\hertz} below the unmodulated fringe maximum.

\section{Intrinsic feedback delay}
The intrinsic feedback delay determines the fundamental temporal lag in transferring atomic frequency information to the laser servo, directly governing the loop bandwidth and high-frequency noise rejection. The effective feedback delay can be decomposed into an atomic-information delay and an update-interval-induced delay.

Atomic measurements accumulate frequency information over finite interrogation intervals, with the centroid of the frequency-sensitivity function defining the effective timestamp of the sampled field. The atomic-information delay is therefore the elapsed time from this timestamp to the state readout. The duration of the readout itself is negligible here.

For a conventional optical lattice clock in which one frequency correction is constructed from $n_1$ consecutive cycles with equal weighting, the atomic-information delay is
\begin{equation}
    \tau_{\mathrm{info}}^{(\mathrm{conv})} = \frac{n_1 T_{\mathrm{c}} - T_{\mathrm{prep}}}{2},
\end{equation}
where $T_{\mathrm{c}} = T_{\mathrm{prep}} + T_{\mathrm{probe}}$ is the cycle time, $T_{\mathrm{prep}}$ is the atomic preparation time, and $T_{\mathrm{probe}}$ is the clock interrogation time.

In the continuous atomic-beam lattice (CABLE) clock architecture, atoms experience an additional transit delay $\tau_{\mathrm{exit}}$ between the exit of the interrogation zone and the readout zone, yielding a total atomic-information delay of
\begin{equation}
    \tau_{\mathrm{info}}^{(\mathrm{cont})} = \frac{T_{\mathrm{probe}}}{2} + \tau_{\mathrm{exit}}.
\end{equation}

The feedback-update periods for the two schemes are
\begin{equation}
    T_{\mathrm{u}}^{(\mathrm{conv})} = n_1 T_{\mathrm{c}}, \qquad
    T_{\mathrm{u}}^{(\mathrm{cont})} = T_{\mathrm{s}},
\end{equation}
respectively, where $T_{\mathrm{s}}$ is the interval between successive corrections applied by the continuous servo. The normalized frequency response of a zero-order hold with update period $T_{\mathrm{u}}$ is
\begin{equation}
    \widetilde{H}_{\mathrm{ZOH}}(f) = e^{-i\pi f T_{\mathrm{u}}}\operatorname{sinc}(\pi f T_{\mathrm{u}}),
\end{equation}
where $\operatorname{sinc}(x)=\sin(x)/x$.
At Fourier frequencies well below the update rate, the phase lag of the zero-order hold is equivalent to a time delay of $T_{\mathrm{u}}/2$. The total effective low-frequency feedback delay is therefore
\begin{equation}
    \tau_{\mathrm{eff}} \simeq \tau_{\mathrm{info}} + \frac{T_{\mathrm{u}}}{2}.
\end{equation}
For the two interrogation schemes, we obtain
\begin{align}
    \tau_{\mathrm{eff}}^{(\mathrm{conv})} &\simeq n_1 T_{\mathrm{c}} - \frac{T_{\mathrm{prep}}}{2}, \\
    \tau_{\mathrm{eff}}^{(\mathrm{cont})} &\simeq \frac{T_{\mathrm{probe}}}{2} + \tau_{\mathrm{exit}} + \frac{T_{\mathrm{s}}}{2}.
\end{align}

For a representative comparison with the same spectral linewidth, we consider Sr1, which operates with $T_{\mathrm{prep}} \approx \qty{0.5}{\second}$, $T_{\mathrm{probe}} \approx \qty{0.3}{\second}$, and $n_1 = 4$ consecutive cycles per correction, giving
\begin{equation}
    \tau_{\mathrm{eff}}^{(\mathrm{conv})} \approx \qty{2.95}{\second}.
\end{equation}
In our CABLE system, $T_{\mathrm{probe}} \approx \qty{300}{\milli\second}$, $\tau_{\mathrm{exit}} \approx \qty{100}{\milli\second}$, and $T_{\mathrm{s}} \approx \qty{0.5}{\milli\second}$, yielding an effective delay of
\begin{equation}
    \tau_{\mathrm{eff}}^{(\mathrm{cont})} \approx \qty{150}{\milli\second} + \qty{100}{\milli\second} + \qty{0.25}{\milli\second} \approx \qty{250}{\milli\second}.
\end{equation}
Consequently, the CABLE architecture reduces the effective delay by more than an order of magnitude compared with the conventional scheme. Even in the limit of long interrogation times ($T_{\mathrm{probe}} \gg T_{\mathrm{prep}}, \tau_{\mathrm{exit}}, T_{\mathrm{s}}$), the delay-reduction factor asymptotically approaches $2n_1 = 8$.

\section{Transit-delay effects in spatially separated readout}

In our continuous atomic-beam readout, the ground- and excited-state populations are probed in spatially separated zones with transit delays $\tau_{\mathrm{g}}$ and $\tau_{\mathrm{e}}$ from the second Ramsey zone ($\Delta\tau=\tau_{\mathrm{e}}-\tau_{\mathrm{g}}\simeq d/v$). Assuming that the atoms travel at a common velocity and that both detection channels are calibrated, simultaneous sampling of the ground- and excited-state signals yields the excitation fraction
\begin{equation}
R(t)=\frac{p(t-\tau_{\mathrm{e}})}{1-p(t-\tau_{\mathrm{g}})+p(t-\tau_{\mathrm{e}})},
\label{eq:R_ratio}
\end{equation}
where $p(t)$ is the true excitation probability at the interrogation exit. 
Assuming a weak harmonic modulation $\delta p(t)=\mathrm{Re}[Ae^{i\omega_{\mathrm{m}}t}]$, the demodulated first-harmonic response $H_\mathrm{d}\cdot A$ provides the error signal for clock stabilization, where the complex transfer factor $H_\mathrm{d}$ governs the transit-delay effects.
Retaining terms to first order in $\delta p$, we obtain
\begin{equation}
H_{\mathrm{d}}(\omega_{\mathrm{m}})=e^{-i\omega_{\mathrm{m}}\tau_{\mathrm{g}}}\!\left[P+(1-P)e^{-i\omega_{\mathrm{m}}\Delta\tau}\right],\quad \left|H_{\mathrm{d}}\right|^2=1-4P(1-P)\sin^2\!\left(\frac{\omega_{\mathrm{m}}\Delta\tau}{2}\right),
\end{equation}
where $P$ is the mean excitation probability.
The differential delay changes both the phase and the magnitude of the first-harmonic response. Adjusting the demodulation phase compensates for the phase shift, but not for the loss of discriminator slope due to destructive interference, which is strongest at $f_{\mathrm m}\Delta\tau=n+1/2$ (with $f_{\mathrm{m}} = \omega_{\mathrm{m}}/2\pi$ and $n = 0, 1, 2, \dots$).

At the center $\nu_0$ of an ideal symmetric Ramsey fringe, the excitation probability under sinusoidal phase modulation satisfies $p(t+T_{\mathrm m}/2)=p(t)$, where $T_{\mathrm m}=1/f_{\mathrm m}$. Each delayed population retains this half-period symmetry, as does their ratio $R(t)$. Thus, differential readout delay alone does not produce a first-harmonic error signal at $\nu_0$, regardless of the demodulation phase. In our actual system, however, lineshape asymmetry causes the \qty{26}{\milli\second} delay to shift the lock point downward by an additional \qty{0.24}{\milli\hertz} relative to the FM lock point, a negligible offset in the present work.

For a quantitative estimate, we use an ideal cosine fringe with $P_{\min}=0.1$, $P_{\max}=0.6$, and $\Delta\nu_{\mathrm{FWHM}}=\qty{1.63}{\hertz}$, corresponding to $T_{\mathrm R}=1/(2\Delta\nu_{\mathrm{FWHM}})\approx\qty{306.7}{\milli\second}$. Both Ramsey zones are driven by the same field, phase-modulated at $f_{\mathrm m}=\qty{8.15}{\hertz}$ with depth $A_{\mathrm m}=0.92$. The phase difference sampled by the atoms in the two zones therefore has a modulation depth of $\beta=2A_{\mathrm m}|\sin(\pi f_{\mathrm m}T_{\mathrm R})| \approx1.84$. A readout delay difference of $\Delta\tau=\qty{26}{\milli\second}$ gives a phase difference of $\omega_{\mathrm m}\Delta\tau=\qty{76.3}{\degree}$ at the modulation frequency.

We obtain the discriminator slope from the first harmonic of $\partial R/\partial\nu$ evaluated at $\nu_0$ using Eq.~\eqref{eq:R_ratio}. With the demodulation phase optimized in each case, the slope is \qty{13.8}{\percent} lower for $\Delta\tau=\qty{26}{\milli\second}$ than for $\Delta\tau=0$. At this delay, the later, excited-state channel contributes \qty{72.0}{\percent} of the total slope along the optimal demodulation axis. The excess group delay relative to $\tau_{\mathrm g}$ in the low-frequency limit is therefore $\tau_{\mathrm{rel}}=0.720\,\Delta\tau\approx\qty{18.7}{\milli\second}$, compared with the Ramsey interrogation delay of $T_{\mathrm R}/2\approx\qty{153.4}{\milli\second}$.

\section{Quantum projection noise with FM spectroscopy}
To gain intuitive insight into the quantum projection noise (QPN) limit under FM spectroscopy locking, we consider a simplified Ramsey model, where the two $\pi/2$ pulses are treated as instantaneous, separated by a free-evolution duration $T_{\mathrm R}$. While realistic experimental conditions introduce deviations from this idealization, their quantitative effect on the QPN level is minimal and will not be calculated explicitly here.

For conventional Ramsey interrogation, QPN arises from the binomial projection of $N$ independent two-level atoms with excitation probability $P$, giving $\mathrm{Var}(P)=P(1-P)/N$. The corresponding fractional-frequency noise is
\begin{equation}
\sigma_{\mathrm{QPN}}=\frac{\sqrt{P(1-P)}}
{\nu_0\left|\partial P/\partial\nu\right|\sqrt{N}}.
\end{equation}

In FM spectroscopy, individual atoms sample different modulation phases $\theta$ and therefore experience different excitation probabilities $P(\theta,\nu)$. 
QPN must consequently be evaluated after applying the same demodulation weighting $w(\theta)$ used to construct the experimental error signal. 
For an atomic flux $\Phi$ and averaging time $\tau$, the fractional-frequency instability limit generalizes to
\begin{equation}
\sigma_{\mathrm{QPN}}(\tau)=\frac{1}{\nu_0\sqrt{\Phi\tau}}
\frac{\sqrt{\left\langle
w^2(\theta)P(\theta)[1-P(\theta)]\right\rangle_\theta}}{
\left|\partial_\nu\left\langle
w(\theta)P(\theta,\nu)\right\rangle_\theta\right|}.
\end{equation}

With the modulation phase defined as $\theta(t)=2\pi f_{\mathrm{m}}(t-T_{\mathrm{R}}/2)$, the excitation probability in Eq.~\eqref{eq:P_e} can be re-expressed as 
\begin{equation}
P(\theta)=\frac{1}{2}[1+C\cos(2\pi\Delta T_{\mathrm{R}}+\beta\cos\theta)].
\end{equation}
Multiplying by the demodulation weight $w(\theta)=\cos\theta$ and averaging over a modulation cycle, we have
\begin{align}
\left\langle
w(\theta)P(\theta,\nu)
\right\rangle_\theta &= -\frac{C}{2}J_1(\beta)\sin(2\pi\Delta T_{\mathrm{R}}),\\
\left\langle
w^2(\theta)P(\theta)[1-P(\theta)]
\right\rangle_\theta &= \frac{1}{8}-\frac{C^2}{16}[1+J_0(2\beta)-J_2(2\beta)],\\
\left|\partial_\nu
\left\langle
w(\theta)P(\theta,\nu)
\right\rangle_\theta\right| &= \pi C T_{\mathrm{R}} J_1(\beta).
\end{align}
With the optimized modulation depth $\beta=1.84$ for maximizing the discriminator slope, the higher-order contrast term $1 + J_0(2\beta) - J_2(2\beta) \approx 0.17$ yields a minor correction and can be safely neglected for simplicity, leading to the final QPN limit:
\begin{equation}
\sigma_\mathrm{QPN}\approx\frac{1.2}{2\pi \nu_0 C T_{\mathrm{R}} \sqrt{\Phi\tau}}.
\end{equation}

\section{Intermodulation noise}

Continuous interrogation eliminates atomic dead time, yet phase modulation and synchronous demodulation can still downconvert clock-laser frequency noise near harmonics of the modulation frequency into the servo bandwidth.

In the short-pulse Ramsey limit, a small angular-frequency fluctuation $\delta\omega(t)$ produces an excitation fluctuation $\delta P(t)=q(t)\int_{t-T_{\mathrm R}}^{t}\delta\omega(s)\,\mathrm{d}s$, where $q(t)=-(C/2)\sin[\beta\cos\theta(t)]$, $C$ is the Ramsey fringe contrast, $\beta=2A_{\mathrm m}\sin(\pi f_{\mathrm m}T_{\mathrm R})$, and $\theta(t)=2\pi f_{\mathrm m}(t-T_{\mathrm R}/2)$. With phase-matched demodulation $r(t)=2\cos\theta(t)$, the weighting function $W(t)=r(t)q(t)$ exhibits half-period symmetry, so only its even Fourier components $W_{2n}=T_{\mathrm m}^{-1}\int_{0}^{T_{\mathrm m}}W(t)e^{-i4\pi n f_{\mathrm m}t}\,\mathrm{d}t$ contribute to noise folding. In the narrow-band, high-loop-gain limit, the resulting intermodulation Allan variance is
\begin{equation}
\sigma_{y,\mathrm{inter}}^2(\tau)\simeq
\frac{1}{\tau}\sum_{n=1}^{\infty}
\left|\frac{W_{2n}}{W_0}\right|^2
\operatorname{sinc}^2(2\pi n f_{\mathrm m}T_{\mathrm R})
S_y(2nf_{\mathrm m}),
\label{eq:PM_Dick_ideal}
\end{equation}
where $S_y(f)$ is the one-sided fractional-frequency noise power spectral density (PSD) of the free-running laser.
The Ramsey response vanishes at all contributing harmonics when $2f_{\mathrm m}T_{\mathrm R}$ is a positive integer. When $f_{\mathrm m}T_{\mathrm R}$ is itself an integer, however, the common phase modulation yields $\beta=0$, eliminating the discriminator. The useful ideal cancellation frequencies are therefore
\begin{equation}
f_{\mathrm m}=\frac{2k+1}{2T_{\mathrm R}},\qquad k=0,1,2,\ldots,
\label{eq:PM_Dick_matching}
\end{equation}
provided the discriminator slope remains nonzero.

To account for finite interaction durations as well as spatially varying coupling and detuning, we compute the frequency sensitivity from the optical Bloch equations and average over uniformly distributed atomic arrival phases, including the demodulation weighting. Choosing the demodulation phase to maximize the static discriminator slope $\mathcal H_0$ and retaining all harmonic-to-baseband coefficients $\mathcal H_m$ (as spatial inhomogeneities can weakly break half-period symmetry), we obtain
\begin{equation}
\sigma_{y,\mathrm{inter}}^2(\tau)\simeq
\frac{1}{\tau}\sum_{m=1}^{\infty}
\left|\frac{\mathcal H_m}{\mathcal H_0}\right|^2
S_y(mf_{\mathrm m}).
\label{eq:PM_Dick_numerical}
\end{equation}
In our system, this yields an intermodulation noise contribution of $4.3\times10^{-19}/\sqrt{\tau}$ (with $\tau$ in seconds) at a modulation frequency of \qty{8.15}{\hertz}. Accounting for uncertainties in the model parameters, the residual intermodulation noise is expected to remain at or below the $10^{-18}/\sqrt{\tau}$ level.


\section{Dick noise in interleaved self-comparison}

In a continuous atomic beam, all atoms undergo the same spatially defined Ramsey sequence at different laboratory times. Let $g_1(\tau)$ denote the single-atom sensitivity function, with $\tau=0$ at the instant of detection. For an atom detected at $t_{\mathrm d}$, its laboratory-frame sensitivity is
\begin{equation}
g_{t_{\mathrm d}}(t)=g_1(t-t_{\mathrm d}).
\end{equation}
The signal recorded in each cycle contains the contributions of all atoms arriving within the detection window. The ensemble sensitivity is therefore obtained by averaging these time-translated single-atom sensitivities over the detection window. 
Assuming uniform atomic flux and detection efficiency within $[t_{\mathrm a},t_{\mathrm b}]$, the overall ensemble sensitivity is given as
\begin{equation}
G(t)=\frac{1}{T_{\mathrm d}}\int_{t_{\mathrm a}}^{t_{\mathrm b}}g_1(t-t_{\mathrm d})\,\mathrm{d}t_{\mathrm d},\qquad T_{\mathrm d}=t_{\mathrm b}-t_{\mathrm a}.
\end{equation} 

\begin{figure*}[htbp]
\centering
\includegraphics[width=1\textwidth]{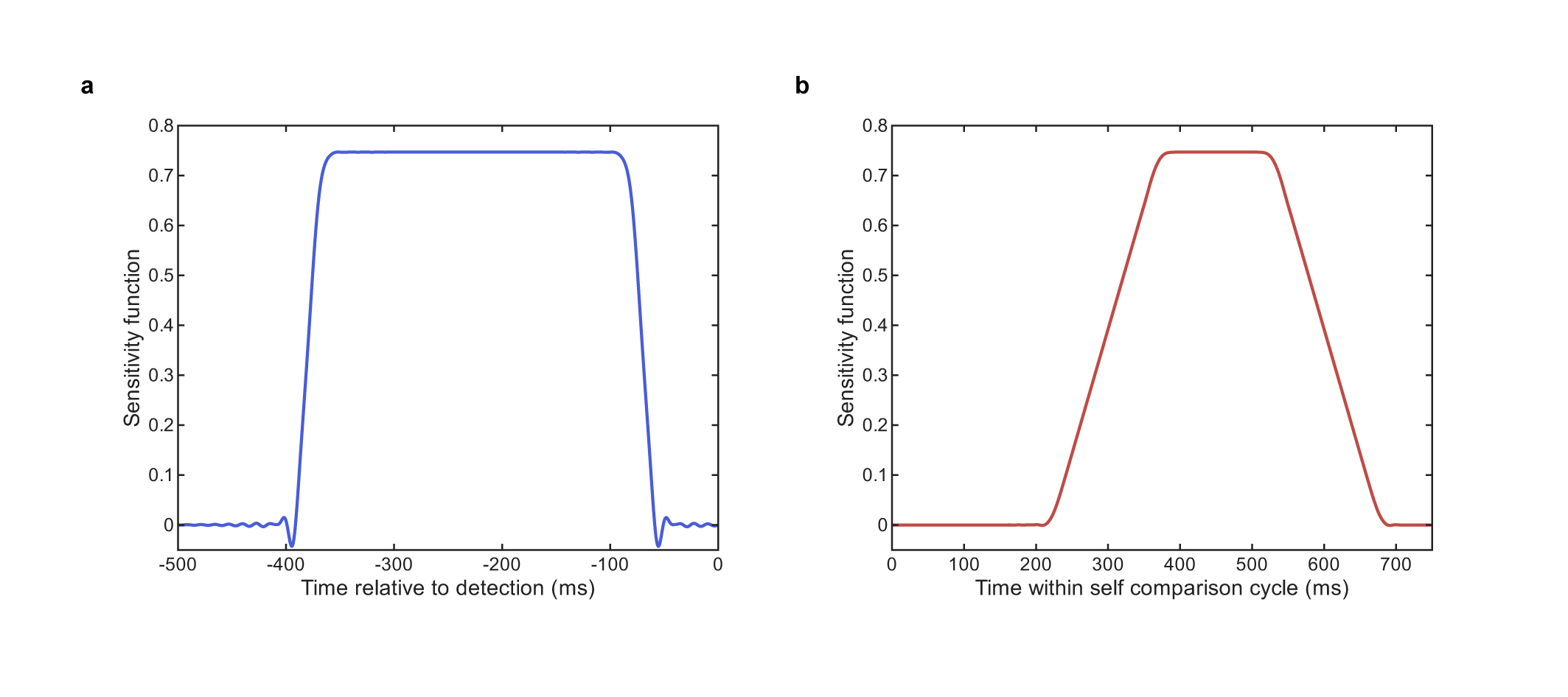}
\caption{Single-atom (\textbf{a}) and ensemble (\textbf{b}) sensitivity functions in a self-comparison measurement cycle.} 
\label{fig.s5}
\end{figure*}

In the interleaved self-comparison, the clock spectroscopy is the same as that in the continuous mode (transport velocity \qty{6.1}{\centi\metre\per\second}, linewidth \qty{1.63}{\hertz}). Each measurement cycle comprises a \qty{600}{\milli\second} settling time and \qty{150}{\milli\second} detection window for feedback.
Figure~\ref{fig.s5}\textbf{a} shows the single-atom sensitivity across the entire Ramsey interrogation and readout zones, referenced to the detection moment. Its functional form is identical to that of a conventional Ramsey clock, except for the weak oscillatory tails arising from the non-rectangular magnetic field distribution.
Over the $[\qty{0}{\milli\second}, \qty{750}{\milli\second}]$ measurement cycle, the detection window is $[\qty{600}{\milli\second}, \qty{750}{\milli\second}]$. The resulting ensemble sensitivity can be obtained as illustrated in Fig.~\ref{fig.s5}\textbf{b}.

The ensemble sensitivity function is combined with the clock laser noise spectrum to evaluate the Dick-effect-limited instability in the self-comparison measurement. The clock laser noise model is constructed from the calculated thermal noise floor, the estimated vibration-induced noise, and the residual noise obtained from the bidirectional beat measurements. 
This yields an estimated instability of $\sigma_{y,\mathrm{Dick}}(\tau)\simeq 4.5\times10^{-16}/\sqrt{\tau}$, which is in good agreement with the measured value of $3.8\times10^{-16}/\sqrt{\tau}$.

\section{Challenges in evaluating systematic uncertainties}
Accurate evaluation of systematic frequency shifts is critical for establishing the total uncertainty budget. Interleaved self-comparison measurements are typically employed to extract the unperturbed clock frequency using well-established physical models. In the bosonic $^{88}\mathrm{Sr}$ CABLE clock, the moving-lattice Doppler shift, probe light shift, and quadratic Zeeman shift are larger than in conventional fermionic optical lattice clocks. Moreover, varying the bias magnetic field or probe light intensity changes both the corresponding frequency shift and the Rabi frequency. Over a wide scan, maintaining a nearly constant Rabi frequency requires adjusting the other parameter. This coupling limits the range over which a single-parameter fit is valid, increasing the statistical uncertainty of the extrapolated clock frequency.

To quantify this extrapolation penalty, we consider a simplified linear model 
\begin{equation}
    y=a+kx,
\end{equation}
where $x$ is the physical parameter, $k$ the frequency shift sensitivity, $a$ the unperturbed frequency offset, and $y$ the measured frequency offset.
Consider $N$ interleaved self-comparison measurements at equally spaced parameter values spanning a total range $\Delta x$ centered on $x_0$. Assuming the same statistical uncertainty $\sigma_y$ for each measurement and neglecting temporal fluctuations in $k$, the uncertainty in the fitted intercept $a$ is 
\begin{equation}
     u(a)=\frac{\sigma_y}{\sqrt N} \left[ 1+\frac{12(N-1)}{N+1} \left(\frac{x_0}{\Delta x} \right)^2 \right]^{1/2}\approx \frac{2\sqrt{3}\sigma_y}{\sqrt{N}}\frac{x_0}{\Delta x}.
\end{equation}
For self-comparison measurements in conventional optical clocks, $x_0/\Delta x$ is typically on the order of unity or less, whereas in our CABLE clock, it is orders of magnitude larger.

A representative example is the moving-lattice Doppler shift. In typical working conditions, the differential frequency $\Delta \nu_{\mathrm L}$ of the two lattice beams is \qty{150}{\kilo\hertz}. The statistical uncertainty of the fractional frequency measurement is typically $5\times10^{-18}$ for a \qty{1.6}{\hour} measurement.
For 7 equally spaced measurements in a range of \qty{70}{\hertz}, the extrapolation uncertainty reaches $1.2\times10^{-14}$. 
For the probe light shift and Zeeman shift, the fitting uncertainties are on the order of $10^{-17}$ under reasonable integration times. 
Although widening the scan range and extending the measurement time would ostensibly improve the statistical precision, the coupling between the spectral lineshape and physical parameters makes it difficult to establish a rigorous nonlinear model, introducing additional model-dependent uncertainties.

Nevertheless, these challenges can be effectively addressed in future upgrades with fermionic isotopes, where two opposite-spin states are simultaneously interrogated by employing symmetric counter-propagating clock beams. The synthesized clock operates with a low bias field and low probe light intensity comparable to conventional clocks, and is free of the moving-lattice Doppler shift and first-order Zeeman shift. This approach could retain the high feedback bandwidth while enabling fractional frequency instability at the $10^{-19}$ level and systematic uncertainty of $10^{-18}$ or below.